\pdfoutput=1
\documentclass[letterpaper,twocolumn,10pt]{article}
\usepackage{usenix2019_v3}
\usepackage{booktabs}
\usepackage{paper-macros}
\usepackage{placeins}
\usepackage{xurl}

\providecommand{\Description}[1]{}
\newcommand{\affmark}[1]{\textsuperscript{#1}}
\AddToHook{cmd/@hangfrom/before}{\raggedright}
\hypersetup{
  linkcolor={green!40!black},
  pdftitle={Portix: Efficient LLM Inference Rescheduling via Progressive KV Cache Migration},
  pdfauthor={Yu Zhao, Shihao Zhou, Boyu Liu, Zaige Fei, Han Tian, Di Chai, Dian Shen, Junxue Zhang}
}

\begin{document}
\date{}
\title{Portix: Efficient LLM Inference Rescheduling\\
       via Progressive KV Cache Migration}
\author{%
  {\normalfont Yu Zhao\affmark{1}, Shihao Zhou\affmark{1}, Boyu Liu\affmark{1},
  Zaige Fei\affmark{1}, Han Tian\affmark{1}, Di Chai\affmark{2},
  Dian Shen\affmark{3}, Junxue Zhang\affmark{1}}\\[4pt]
  \affmark{1}\,University of Science and Technology of China\\
  \affmark{2}\,Shanghai University of Finance and Economics\\
  \affmark{3}\,Southeast University}
\maketitle

\raggedbottom
\begin{abstract}
In multi-instance large language model~(LLM) serving, dynamic request arrivals and unpredictable autoregressive decoding can create runtime resource inefficiencies such as GPU external memory fragmentation and load imbalance, complicating low-latency serving under high load. Runtime rescheduling can mitigate such inefficiencies by moving active requests across GPUs, but existing live-migration mechanisms require the full KV cache to be transferred before the source-side memory can be released. As a result, rescheduling decisions may take \emph{long} to become effective, limiting their ability to promptly adjust resource allocation under evolving resource pressure. This paper revisits whether destination-side decoding must wait for full KV cache transfer. We observe temporal sparsity stability, where partial KV cache remains important over a short decoding window. With this property, the destination can resume decoding after receiving the temporally stable critical KV cache, while the remaining KV cache is refilled in the background. This enables earlier request handoff and source-side memory reclamation. So we design \sys, a rescheduling system for progressive KV cache migration. \sys exposes lightweight block-level attention statistics, selects migration-friendly requests with stable critical KV cache, and progressively refills the remaining KV cache after handoff. Our evaluation shows that, compared to a state-of-the-art rescheduling system, \sys reduces migration handoff latency by up to 6.89$\times$ and lowers migration-time KV cache footprint by about 30\%, while preserving generation quality. In the main mixed-workload evaluation, compared with Llumnix, \sys reduces mean time-to-first-token~(TTFT) by up to 24.0\% and reduces P99 request latency and P99 TTFT by 27.1\% and 47.3\% on average, respectively.
\end{abstract}

\section{Introduction}
\label{sec:introduction}

In multi-instance large language model~(LLM) serving, dynamic request arrivals and unpredictable output lengths cause resource demand to evolve throughout execution, making it difficult to maintain low serving latency and efficiently utilize GPU memory under high load~\cite{Mooncake,DeepSeekV3,Llumnix,Teola}. As requests finish at different times, free GPU memory can become unevenly distributed across instances: no single instance may have enough memory to admit a new request, even when aggregate free memory is sufficient. Meanwhile, requests that generate longer outputs than anticipated continue to accumulate KV cache, potentially pushing instances toward their memory limits even when their initial memory utilization was low. Consequently, dispatch decisions based on resource availability at request arrival may become suboptimal as execution progresses, motivating runtime rescheduling to redistribute requests across instances.

Rescheduling a running request across instances requires migrating its execution state, which is dominated by the KV cache. To minimize service interruption, Llumnix~\cite{Llumnix} adopts live migration: the request continues decoding on the source instance while its KV cache is incrementally transferred to the destination. However, near-zero downtime does not imply fast migration completion. The destination can take over decoding, and the source can release the request's KV cache, only after the full cache, including newly generated entries, has been transferred. Our experiments~(\secref{subsection:live-migration-takes-long-to-complete}) show that migrating a 32K-context request on Llama-3.3-70B~\cite{llama33_70b_instruct_hf} takes about 16.7 seconds. This prolonged completion time delays the benefits of defragmentation, load balancing, and out-of-memory (OOM) prevention: queued requests remain blocked while the source retains both the migrated request's decoding load and KV cache. Meanwhile, transferred KV cache temporarily occupies memory on both instances, consuming capacity needed by other requests in memory-bound serving. Slow migration therefore postpones resource relief while prolonging additional memory consumption.

To address these limitations, we revisit the key assumption behind live migration: \emph{is full KV cache indeed needed?} Our analysis suggests that near-term decoding can proceed with a critical subset. However, KV importance can change as decoding proceeds~\cite{InfiniGen, ShadowKV}, so the subset must remain useful until refill. We call this persistence \emph{temporal sparsity stability}. While spatial sparsity identifies important KV entries at a given decoding step~\cite{jiang2024minference, QUEST}, temporal sparsity stability concerns whether the selected entries remain useful across the migration window. A subset suitable for one step may therefore be insufficient for early handoff across multiple steps. This creates an opportunity for progressive migration: hand off decoding with critical KV cache, then refill the remaining cache in the background.

Realizing this opportunity requires coordinating partial-cache decoding with asynchronous refill, selecting requests that provide timely memory relief while maintaining temporal stability, and obtaining the attention statistics needed for these decisions with little decoding overhead. We design \sys, an LLM rescheduling system based on progressive KV cache migration~(\secref{sec:design}). Its migration protocol coordinates early handoff, background refill, and incremental source-side memory release. Temporal Importance inDEX~(\idx) selects requests and critical subsets using migration benefit and temporal stability. A lightweight FlashAttention extension supplies block-level attention information through compact statistics collection and on-demand reconstruction.

We implement \sys on top of Llumnix, using a modified vLLM runtime as the execution backend. We evaluate \sys across multiple model scales and workloads on a 24-GPU RTX~3090 cluster and an 8-GPU A800 server. Compared with Llumnix, \sys reduces handoff latency by up to 6.89$\times$, lowers migration-time KV cache footprint by about 30\%, and releases source-side KV cache 1.96--4.49$\times$ faster. In the main evaluation, these benefits translate into improved end-to-end serving performance under high load: mean time-to-first-token~(TTFT) decreases by up to 32.9\% over vLLM and 24.0\% over Llumnix, while P99 TTFT decreases by 47.3\% on average compared with Llumnix. Across the evaluated serving workloads, \sys incurs negligible aggregate quality impact and minimal time-per-output-token~(TPOT) overhead.

\section{Background}
\label{sec:background} 

\subsection{Multi-Instance LLM Serving}

Modern LLM inference services are typically deployed as multiple serving instances over GPU clusters~\cite{Prism, thunderserve, SpotServe,BlitzScale}. Each instance hosts the model and serves requests. A cluster-level scheduler makes a one-shot dispatch decision for each incoming request based on the current load and available resources of each instance~\cite{SGLang, vLLM}. After dispatch, the request is first processed in the prefill phase and then served through autoregressive decoding, during which its KV cache grows with the generated sequence.
\subsection{KV Cache Live Migration}

As request memory footprints continue to evolve after admission, one-shot scheduling decisions can become suboptimal. Memory pressure can become uneven across instances, causing some instances to approach OOM while others remain underutilized. Free memory may also become fragmented across the cluster, preventing new requests from being admitted despite sufficient aggregate capacity. Existing systems mitigate OOM risks through preemption and recomputation, as in vLLM~\cite{vLLM}, or by offloading KV cache to CPU or SSD~\cite{FLEXGEN, HCache, Pie}. While effective for memory management within an individual instance, these mechanisms do not directly address cross-instance resource inefficiencies. These challenges motivate runtime request rescheduling, which aims to adjust resource allocation after admission to relieve memory pressure, mitigate load imbalance, and admit requests blocked by fragmented free memory.

To address runtime resource inefficiencies such as cross-instance load imbalance and external memory fragmentation, rescheduling is typically realized by migrating running requests across instances. Since the KV cache dominates a request's execution state during decoding, request migration primarily requires transferring KV cache from the source instance to the destination instance. A straightforward approach would stop the request on the source instance, migrate its KV cache to the destination instance, and then resume decoding. However, such migration interrupts ongoing inference, leading to increased latency. This interruption, referred to as \emph{downtime}, becomes a key challenge for practical rescheduling. To minimize downtime, Llumnix~\cite{Llumnix} adopts KV cache live migration, which is inspired by virtual machine (VM) live migration~\cite{live_migration_on_vm}.

\begin{figure}[t]
    \centering
    \includegraphics[width=0.45\textwidth]{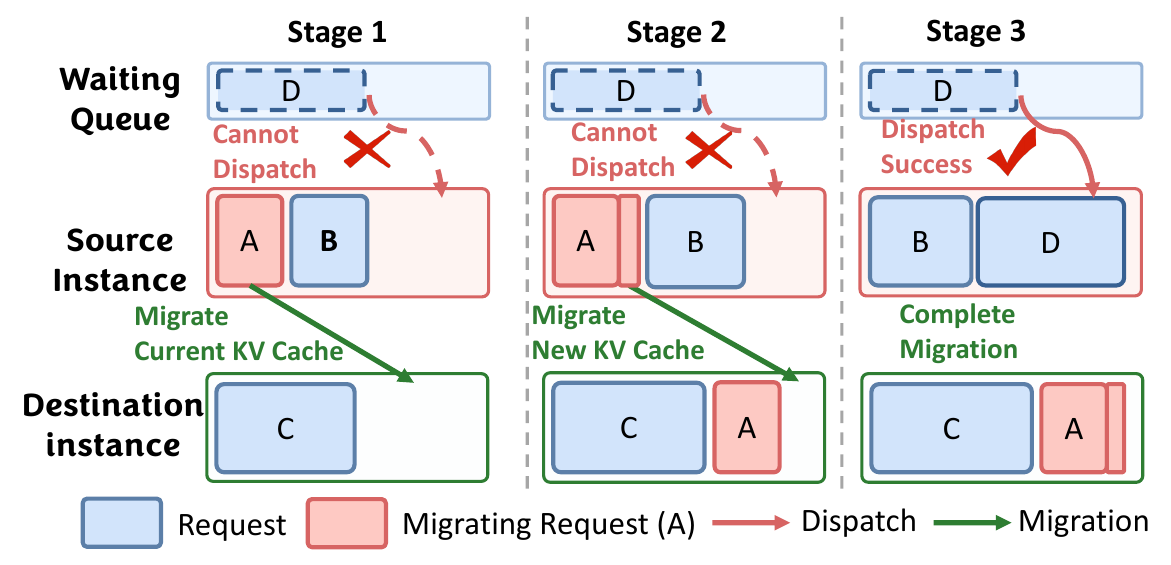}
    \caption{Illustration of live migration to solve memory fragmentation. The migration begins at Stage 1 and completes at Stage 3. This period represents the time for live migration.}
    \label{fig:lm_overview}
\end{figure}

In VM live migration, memory pages are iteratively copied while the VM continues running, and pages modified during migration (i.e., dirty pages) are synchronized at the final stage. As illustrated in \figref{fig:lm_overview}, Llumnix extends this approach to LLM serving by enabling incremental KV cache transfer during decoding on the source instance. After the existing KV cache has been migrated, newly generated KV cache is continuously tracked and transferred, analogous to dirty page synchronization. Decoding on the destination instance can begin only after the entire KV cache has been transferred. This design enables near-zero downtime and avoids interrupting the decoding process, but it also makes full KV cache transfer a prerequisite for destination-side decoding. As discussed in \secref{subsection:live-migration-takes-long-to-complete}, this requirement fundamentally limits the effectiveness of runtime rescheduling.

\section{Motivation}

Although KV cache live migration achieves near-zero downtime, its long completion time delays the benefits of rescheduling and introduces additional memory overhead. This section first quantifies the completion time of existing live migration, then analyzes its impact on rescheduling, and finally presents the opportunities that motivate progressive migration.

\label{sec:motivations}

\subsection{Live-migration Takes Long to Complete} 
\label{subsection:live-migration-takes-long-to-complete}

\begin{figure}[t]
    \centering
    \includegraphics[width=0.45\textwidth]{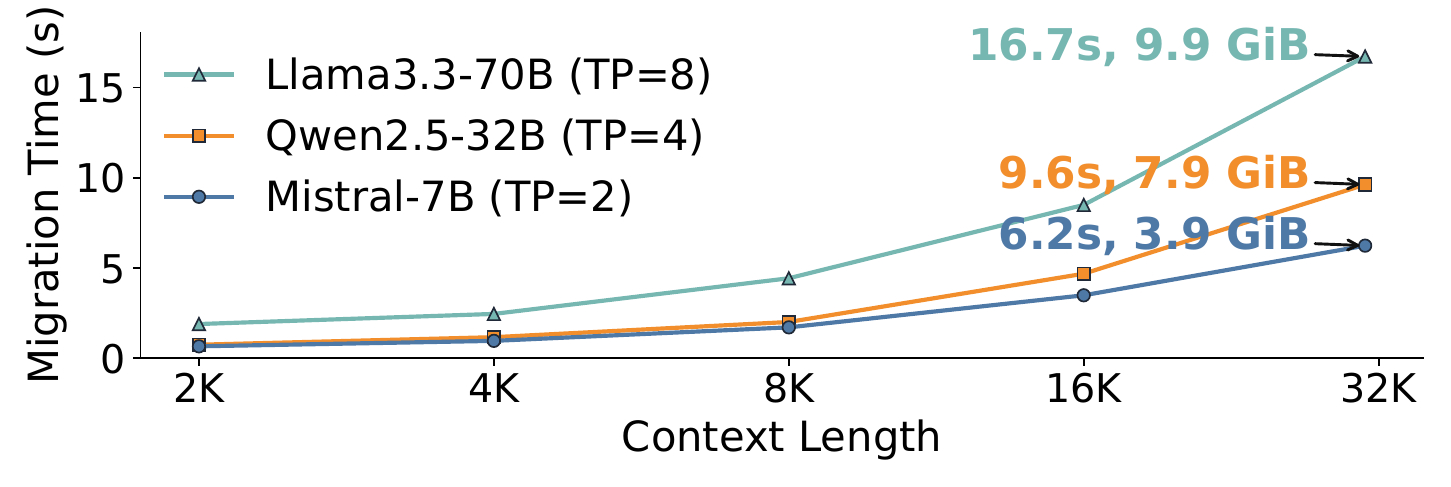}

    \caption{Completion time of existing KV cache migration across different context lengths.}
    \label{fig:migration_time}
\end{figure}

First, we measure the completion time of the live migration mechanism adopted by Llumnix, as shown in \figref{fig:migration_time}. To characterize the cost of cross-instance KV cache migration, we deploy two serving instances on two 8-GPU servers connected through a 100~Gbps network, with the detailed hardware and system configuration described in \secref{sec:evaluation}. We evaluate three representative models, Mistral-7B~\cite{mistral7binstructv03}, Qwen2.5-32B~\cite{qwen2.5}, and Llama-3.3-70B~\cite{llama33_70b_instruct_hf}, across different context lengths. As shown in \figref{fig:migration_time}, at 32K context length, migrating the KV cache takes 6.2s for Mistral-7B, 9.6s for Qwen2.5-32B, and 16.7s for Llama-3.3-70B, corresponding to 3.9 GiB, 7.9 GiB, and 9.9 GiB of transferred KV cache, respectively. The completion time becomes substantial once requests accumulate large KV cache.

This long completion time is not determined by network bandwidth alone. KV cache migration transfers a large, dynamically evolving runtime state rather than a static contiguous buffer. The page-based KV cache layout is not contiguous, and migration must handle metadata updates, synchronization with ongoing inference, and contention for bandwidth resources. As a result, the end-to-end migration throughput can be much lower than the nominal bandwidth of the underlying interconnect. This also limits the benefit of optimized transfer engines~\cite{Mooncake} that overlap KV cache transmission with computation. Such overlap is effective for prefill-to-decode transfer, where per-layer prefill computation provides relatively large overlap opportunities. In contrast, decoding-to-decoding migration offers only a small overlap window at each step: decoding performs limited computation per token, while the accumulated KV cache may be large. Consequently, even optimized migration may still span many decoding steps before completion, leading to two consequences.

\begin{figure}[t]
    \centering
    \includegraphics[width=0.43\textwidth]{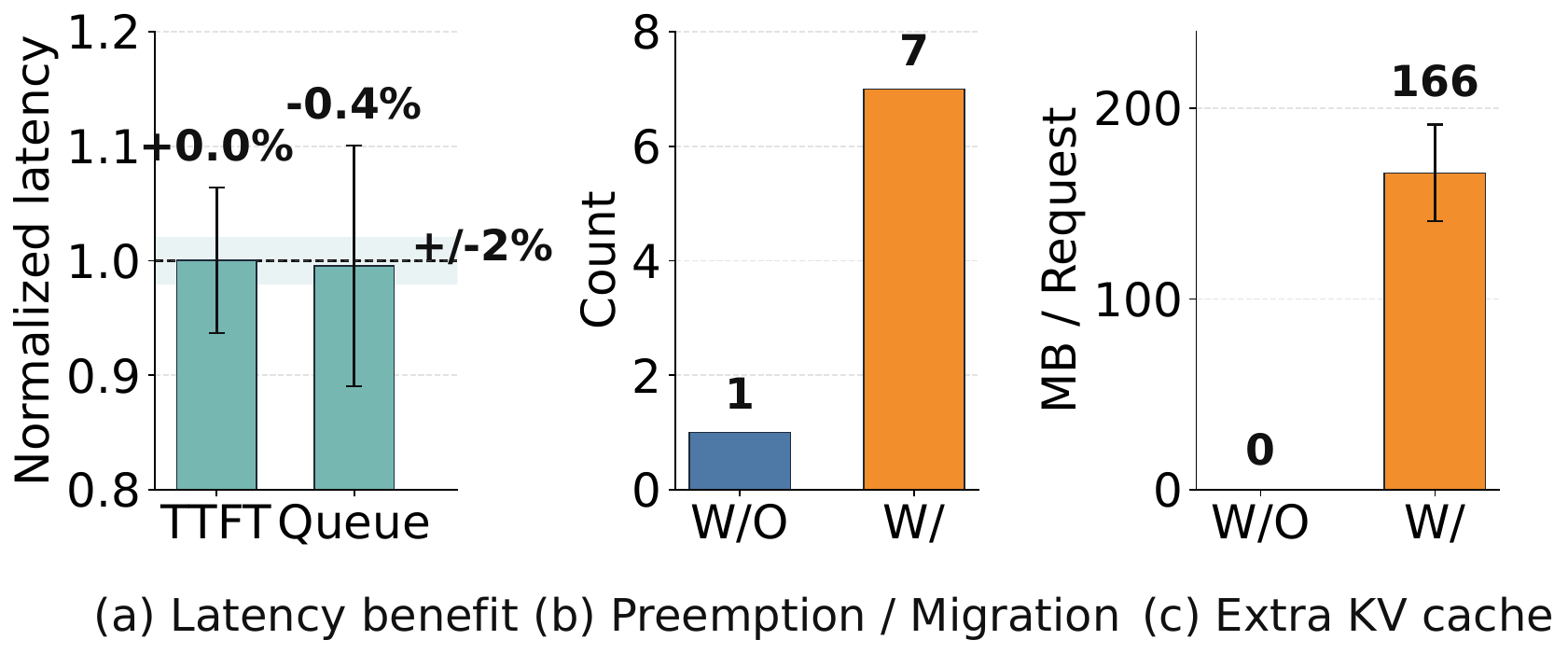}

    \caption{Live migration brings negligible latency improvement but incurs extra memory overhead. 
}
    \label{fig:migration_no_benefits}
\end{figure}

\parab{Compromised Rescheduling Benefits.} 
The primary objectives of rescheduling,~\ie, defragmentation, OOM prevention, and load balancing, rely on timely source-side resource release. However, live migration releases source-side resources only after the entire KV cache has been migrated. 

As illustrated in \figref{fig:lm_overview}, live migration delays the benefit of defragmentation. Even after the system decides to migrate a running request to make room for a queued request, the source must retain the migrated request's KV cache until the full transfer completes. The queued request therefore cannot be admitted promptly, postponing the expected reductions in queueing latency and TTFT. \figsubref{fig:migration_no_benefits}{a} presents the behavior of an instance during a high-load period. Since the instance already hosts multiple running requests, enabling migration provides little immediate benefit: the average queueing latency and TTFT remain similar to those observed without migration. This indicates that migration does not promptly relieve memory fragmentation. Overall, live migration may fail to translate rescheduling decisions into timely performance improvements.

\parab{Excessive Resource Consumption.}
Live migration also introduces KV cache duplication. Before migration completes, the migrated KV cache is kept on both the source and destination instances, increasing GPU memory usage and aggravating the memory bottleneck. This effect is especially problematic in memory-bound LLM serving. As shown in \figsubref{fig:migration_no_benefits}{b}, the system triggers seven live migrations under this workload to mitigate one preemption, but each migration introduces an average of 166~MB of additional GPU memory usage~(\figsubref{fig:migration_no_benefits}{c}). As KV cache size increases with longer contexts and larger models, both the amount of duplicated KV cache and the migration time also increase, further reducing effective serving capacity.

\parab{Root Cause.}
Existing live migration couples destination-side decoding resumption with full KV cache migration: the source instance must retain the request state and continue decoding throughout migration, and can release source-side resources only after migration completes. This design compromises the rescheduling benefits and introduces excessive resource consumption.

\subsection{Opportunity: Progressive Migration}
\label{subsection:opportunities}
The above limitation motivates us to relax the requirement of existing live migration. Instead of migrating the entire KV cache before destination-side decoding can resume, we ask whether migration can proceed progressively: transferring the stable critical KV cache first to enable early decoding resumption, and migrating the remaining KV cache afterward. This opportunity depends on two questions: whether the critical KV cache can preserve short-term generation quality before the remaining KV cache is restored, and whether the effectiveness of progressive migration varies across requests.

\begin{figure}[t]
    \centering
    \includegraphics[width=0.42\textwidth]{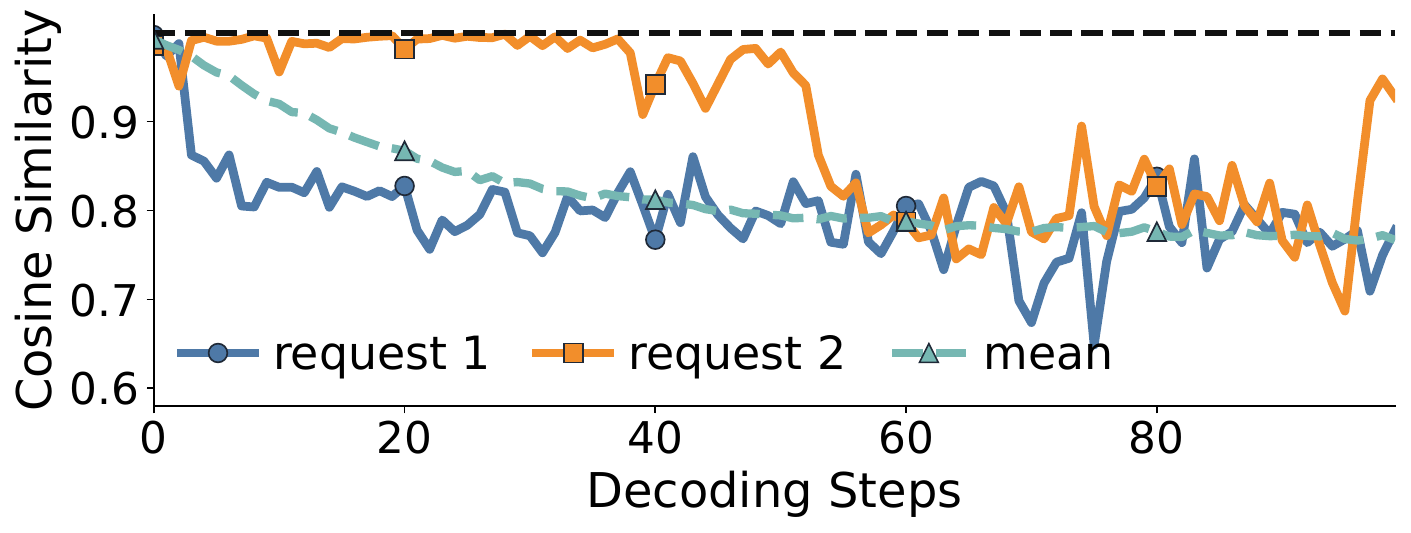}
    \caption{Attention-pattern similarity between decoding with partial KV cache and decoding with full KV cache on Multi-News dataset using Mistral-7B. }
    \Description{
    Attention Similarity
  }
    \label{fig:attention_similarity}
\end{figure}

\parab{Experimental Setting.}
We use full KV cache inference as the baseline and emulate progressive migration by allowing the destination to decode with only selected KV pages before the full KV cache is refilled. Unless otherwise specified, we retain the top 25\% KV pages selected by page-level attention weights. We evaluate Mistral-7B~\cite{mistral7binstructv03} on GovReport and Multi-News using ROUGE-L~\cite{LongBench}, and Qwen3-4B-Thinking~\cite{qwen3technicalreport} on MATH-500~\cite{mathdataset} using accuracy.

\begin{figure}[t]
    \centering
    \includegraphics[width=\linewidth]{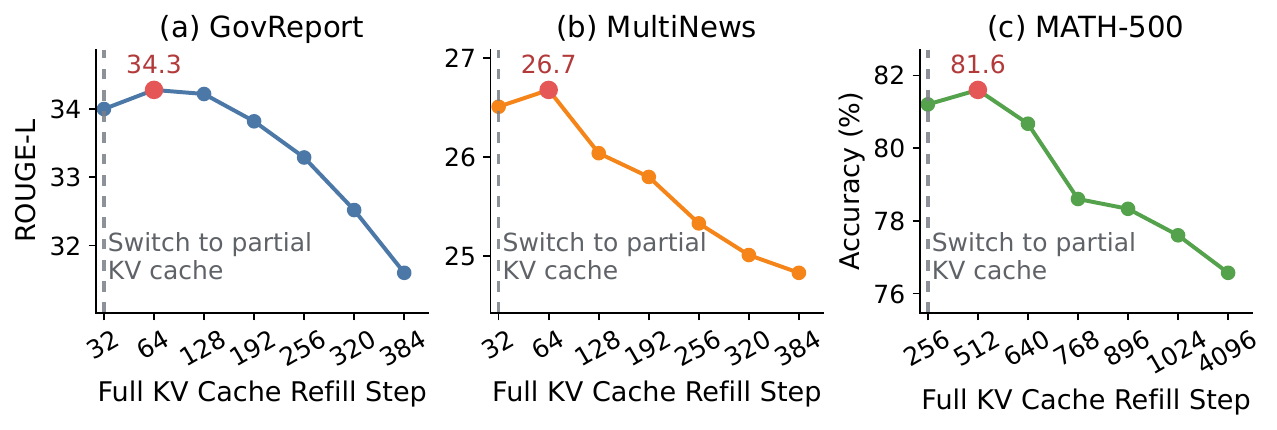}
    \caption{Impact of full KV cache refill step on generation quality. The x-axis denotes the decoding step at which the full KV cache is refilled after switching to partial KV cache. }
    \Description{
    The destination decodes with partial KV cache after top-k page selection starts, and the full KV cache is refilled at different decoding steps. The gray dashed line marks the start of top-k page selection.
  }
    \label{fig:insight1}
\end{figure}

\begin{figure}[t]
    \centering
    \includegraphics[width=0.45\textwidth]{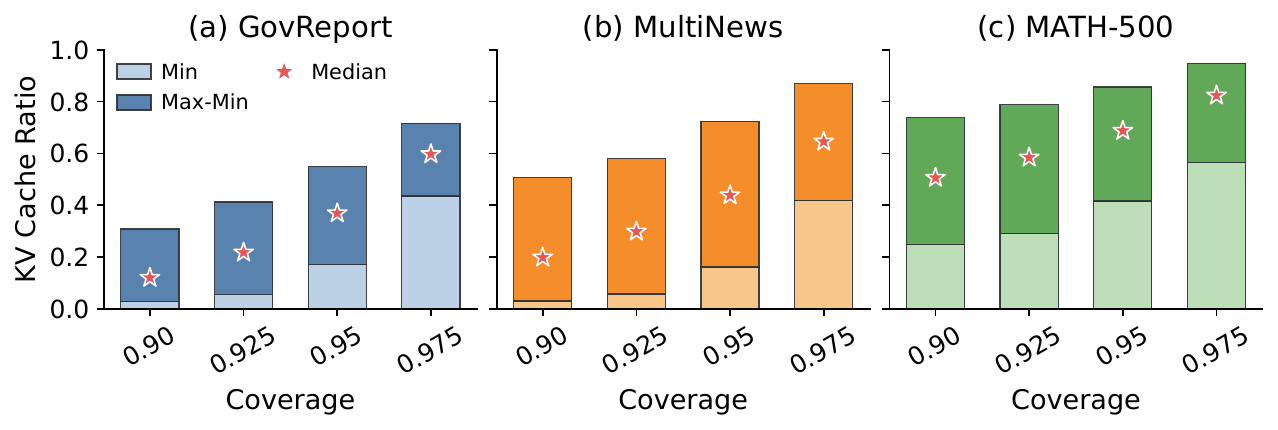}
    \caption{Required KV cache ratios for preserving attention similarity across requests. }
    \Description{
    Insight2
  }
    \label{fig:insight2}
\end{figure}

\parab{Decoding with Partial KV Cache Exhibits Temporal Sparsity Stability.}
We first examine whether decoding with partial KV cache can preserve similar attention patterns to full-cache decoding. We measure the cosine similarity between the attention distributions obtained with partial KV cache and those obtained with full KV cache across decoding steps. As shown in \figref{fig:attention_similarity}, requests maintain relatively high attention-pattern similarity shortly after switching to partial KV cache. During the first 20 iterations, the mean similarity remains above 85\%. Although the mean similarity gradually decreases as decoding proceeds, some requests can preserve high similarity over tens of decoding steps. This indicates that KV cache importance does not change arbitrarily; instead, it often exhibits temporal sparsity stability, during which partial KV cache remains sufficient to approximate attention behavior. Since the attention output is a weighted aggregation of value vectors, similar partial-cache and full-cache attention distributions suggest that the resulting attention outputs remain close within the short decoding window.

We further study whether this attention-pattern stability translates into stable generation quality before the full KV cache is refilled. As shown in \figref{fig:insight1}, after switching to partial KV cache, the destination continues decoding using only the selected KV cache, while the omitted KV cache is restored at different steps. The results show that partial KV cache can preserve generation quality only within a limited temporal window.  At the latest refill point, generation quality drops by 7.05\%, 9.31\%, and 9.43\% on the three workloads, respectively. In contrast, generation quality remains close to the full-cache baseline when the remaining KV cache is restored early. This suggests that partial KV cache should serve as a temporary bridge rather than a replacement for full KV cache. A progressive migration system can therefore first migrate the stable critical KV cache to quickly resume decoding at the destination, and then migrate the remaining KV cache to restore full-context decoding.

\parab{Progressive Migration Benefits are Request-Dependent.}
The above observation establishes the feasibility of progressive migration, but not all requests benefit from it equally. To investigate this, we no longer fix the retained KV cache ratio. Instead, for each request, we measure the minimum KV cache ratio required to reach a target attention-weight coverage at the migration point. We consider four coverage targets, 90\%, 92.5\%, 95\%, and 97.5\%, and, for each dataset, report the requests with the highest and lowest required KV cache ratios. As shown in \figref{fig:insight2}, the required KV cache ratio varies substantially across requests. Even under the same coverage, different requests require very different amounts of KV cache.   For example, when the target attention-weight coverage is 95\%, the max-to-min required KV cache ratio is 3.20$\times$, 4.45$\times$, and 2.05$\times$ across the three datasets, respectively. This indicates that some requests require only a smaller fraction of KV cache to achieve coverage, which reduces the initial transfer time.

\begin{figure}[t]
    \centering
    \includegraphics[width=0.475\textwidth]{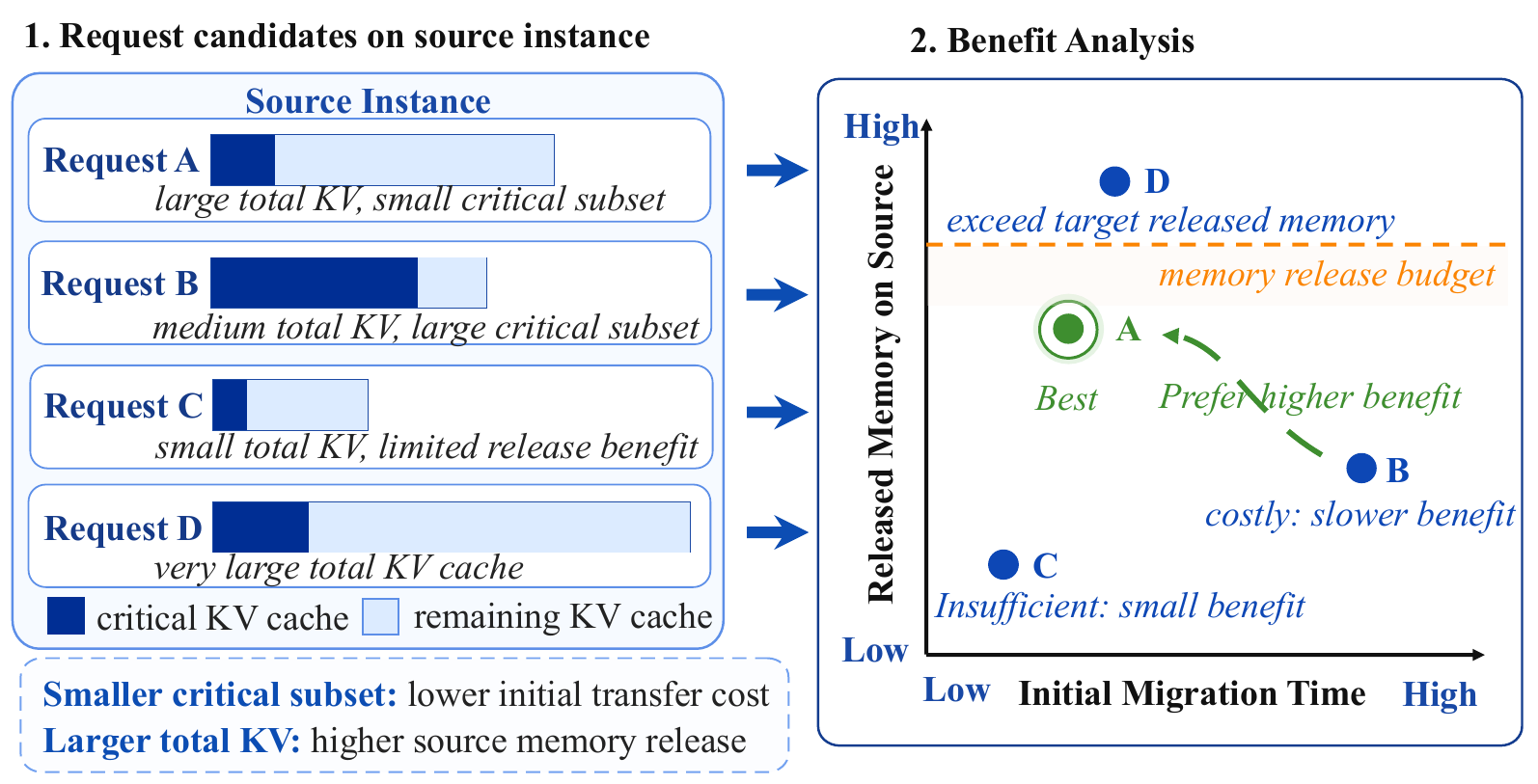}
    \caption{Illustration of request selection based on benefits analysis. }
    \Description{
    Insight2_gap
  }
    \label{fig:insight3}
\end{figure}

This heterogeneity directly affects migration benefits. As illustrated in \figref{fig:insight3}, the best candidate is not necessarily the request with the largest total KV cache or the smallest stable critical KV cache. A useful migration should release enough source-side memory to satisfy the current rescheduling need while requiring only a small critical subset before handoff. Requests that release too little memory provide limited benefit, whereas requests that require a large critical subset delay handoff and postpone benefit realization. Therefore, the scheduler should prioritize requests that provide sufficient source-side relief with low initial migration cost.

\parab{Summary.}
These observations identify temporal sparsity stability as the key opportunity for progressive KV cache migration. Partial KV cache can serve as a temporary bridge for near-term decoding, but the full KV cache must be restored eventually. As migration benefits are request-dependent, a progressive migration system should select suitable requests, migrate their stable critical KV cache first, and then refill the remaining KV cache to restore full-context decoding.

\section{\sys Design}
\label{sec:design}

\begin{figure}[t]
    \centering
    \includegraphics[width=\linewidth]{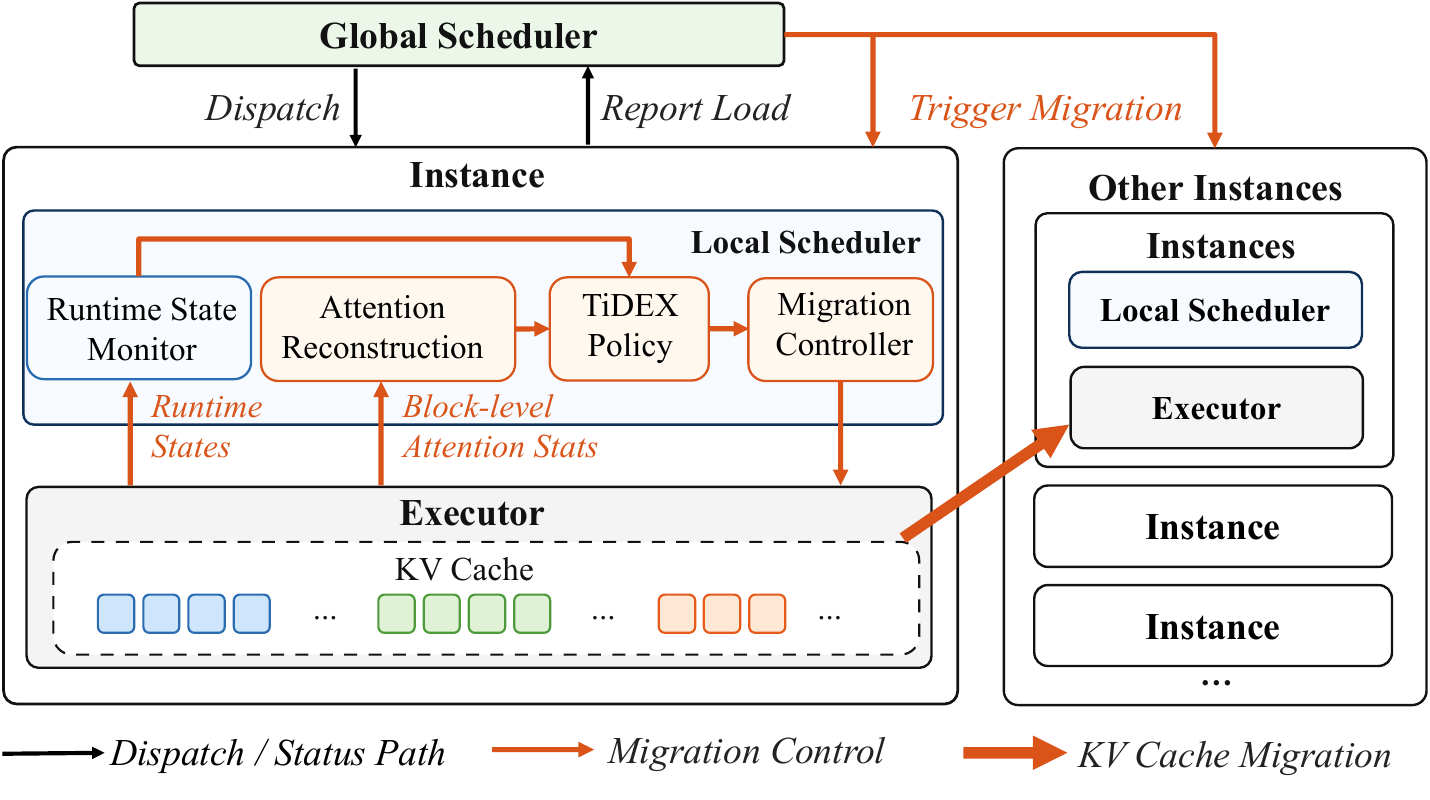}

    \caption{\sys architecture.}
    \label{fig:design_architecture}
\end{figure}

Inspired by these observations, we present \sys, an efficient LLM inference rescheduling system that enables progressive KV cache migration. \sys builds on the distributed multi-instance serving architecture adopted by prior systems such as vLLM~\cite{vLLM} and Llumnix~\cite{Llumnix}, but targets a different migration objective: enabling a request to be rescheduled before its full KV cache has been transferred. As shown in \figref{fig:design_architecture}, \sys consists of a global scheduler and multiple inference instances. The global scheduler dispatches incoming requests to inference instances and initiates migration when runtime state reveals load imbalance or memory fragmentation. Within each instance, the executor runs LLM inference and manages the KV cache, while the local scheduler uses runtime state and attention statistics to select migration candidates. The migration controller then executes progressive KV cache migration.

\subsection{Overview and Challenges}
Realizing progressive KV cache migration in online LLM serving raises three key challenges.

\parab{C1: How can we maintain correct request execution with partial KV cache and asynchronous refill?}
Progressive migration requires the destination to resume decoding before the full KV cache has arrived. The destination must construct an executable request state from request metadata, the stable critical KV cache, and the incremental KV cache generated during migration. After handoff, the remaining KV blocks are refilled in the background and may arrive out of their original order. The challenge is to let the destination continue decoding with partial KV cache while asynchronously incorporating out-of-order KV blocks into the running request state.

\parab{C2: How can we identify migration-friendly requests that provide rescheduling benefits?}
As illustrated in \figref{fig:insight3}, progressive migration is effective only when the system can choose requests that provide early source-side relief with low pre-handoff transfer cost. Existing local migration policies~\cite{Llumnix} typically rely on static request characteristics, such as request length or queue status. However, these heuristics are insufficient for progressive KV cache migration. A long request can release substantial memory after migration, but may require a larger critical KV cache before handoff, while a short request may be easy to migrate but provide little source-side relief. Moreover, the critical KV cache should remain stable over the short window in which the destination decodes before the remaining KV cache is refilled. The challenge is to jointly account for migration benefit, pre-handoff transfer cost, and temporal sparsity stability when selecting requests to migrate.

\parab{C3: How can we expose attention statistics without compromising optimized attention kernels?}
Attention statistics are necessary for identifying which parts of KV cache are likely to be important for near-term decoding. However, current LLM serving systems rely on optimized attention kernels such as FlashAttention~\cite{dao2022flashattention,dao2023flashattention} and FlashInfer~\cite{FlashInfer}, which avoid materializing the full attention matrix to reduce I/O traffic. Directly extracting fine-grained attention weights would require falling back to unoptimized attention kernels, introducing prohibitive overhead. The challenge is to expose migration-useful attention information while preserving the optimized attention kernels.

\subsection{Progressive KV Cache Migration}
\label{sec:progressive-kv-cache-migration}

\begin{figure}[t]
    \centering
    \includegraphics[width=0.43\textwidth]{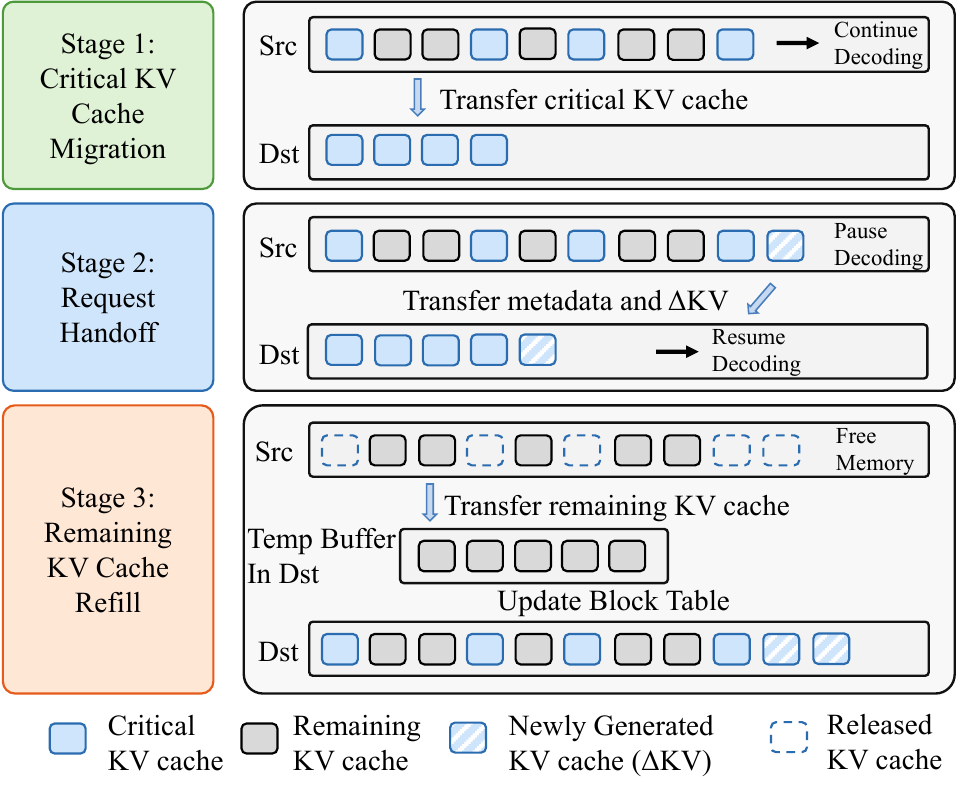}

    \caption{Overview of the progressive migration.}
    \label{fig:migration_overview}
\end{figure}

To provide early rescheduling benefits before full KV transfer completes, \sys uses a progressive migration mechanism that separates request handoff from full KV cache transfer while preserving a correct request state. For a selected migration candidate, the source first transfers the stable critical KV cache needed for early handoff. After this subset and the incremental KV cache generated during the transfer reach the destination, request ownership moves from the source to the destination. The destination then owns a partial but executable request state: it can continue decoding with the received KV cache, while the remaining KV cache is refilled asynchronously in the background. \figref{fig:migration_overview} illustrates this migration mechanism.

\parab{Stage 1: Critical KV Cache Migration.}
In the first stage, \sys migrates the stable critical KV cache selected by \idx for early handoff. The destination pre-allocates memory for these KV blocks, and the source streams them to the destination while continuing inference. During this stage, only the source remains the active executor of the request.

\parab{Stage 2: Request Handoff.}
In the second stage, \sys briefly pauses the request on the source and transfers the incremental KV cache generated during Stage~1, together with the necessary request metadata. After receiving the stable critical KV cache, the incremental KV cache, and the metadata, the destination reconstructs an executable request state and takes over decoding. This handoff defines when request ownership and execution move from the source to the destination. The source can then release the KV cache that has been incorporated at the destination, freeing memory before full KV transfer completes.

\parab{Stage 3: Remaining KV Cache Refill.}
After handoff, \sys refills the remaining KV cache while decoding continues at the destination. The refill order follows the priority produced by \idx, so KV blocks that are more likely to affect near-term decoding are restored earlier. Because refill blocks may arrive after the request has advanced and out of their original sequence order, the destination cannot simply append them to the running request state. Instead, it receives each refill batch into temporary KV cache storage and updates the logical block table to map the new physical blocks back to their original virtual block indices. As PagedAttention separates logical block tables from physical storage, incorporating a refill batch only requires updating the block-table entries for the corresponding virtual block indices. After each batch has been incorporated at the destination, the source releases the corresponding source-side KV cache. While this protocol preserves execution-state and block-mapping consistency, partial-cache decoding before full refill need not produce token-identical outputs to full-cache execution; \sys bounds quality risk via stability-aware selection and progressive refill.

\subsection{Migration Scheduling with \idx}
\label{sec:migration-policy}

\sys makes migration decisions at two levels. A global controller periodically collects per-instance runtime state, including active requests, queued requests, and available KV cache blocks, to identify overloaded or memory-constrained sources and destinations with sufficient free capacity. Given a selected source--destination pair, the local scheduler chooses which active request to migrate. This choice must balance three factors: the amount of source-side KV cache that can be released, the amount of stable critical KV cache that must be transferred before handoff, and the stability of critical KV blocks across nearby decoding windows. \sys addresses this problem with \idx, a request-selection policy that estimates migration benefit and temporal sparsity stability.

\idx estimates migration benefit by comparing useful memory relief against pre-handoff transfer cost. Let $N_r$ denote the number of KV cache blocks occupied by request $r$, and let $R_s$ denote the number of blocks that the source instance needs to release. The useful memory relief is bounded by $\min(N_r, R_s)$, since releasing more blocks than the current demand does not provide additional immediate benefit. To estimate pre-handoff cost, \idx sorts the request's KV cache blocks by their current block-level attention weights and selects the smallest subset whose cumulative attention weights reach the coverage threshold $\rho$. We use $\rho=70\%$ by default, which we empirically find provides a good trade-off between migration efficiency and generation quality. Let $K_\rho(r)$ denote the number of selected critical KV blocks. \idx then scores each request as:
\[
\mathrm{Benefit}(r) = \frac{\min(N_r, R_s)}{K_\rho(r)}.
\]
This score favors requests that provide sufficient source-side memory relief with a small pre-handoff KV transfer.

\begin{figure}[t]
    \centering
    \includegraphics[width=0.46\textwidth]{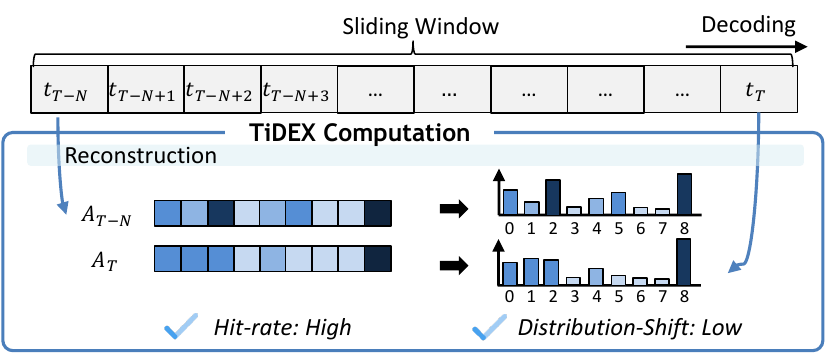}
    \caption{An example of \idx computation.}
    \label{fig:tidex}
\end{figure}

Among high-benefit candidates, \idx further evaluates whether the selected KV blocks remain stable over a short horizon. \sys represents the importance of each KV block with reconstructed block-level attention weights, denoted as $A$ and described in \secref{sec:attention-weights-extension-for-flashattention}. As shown in \figref{fig:tidex}, \sys maintains these weights at the current decoding step, $A_T$, and at an earlier step, $A_{T-N}$. For each candidate request $r$, \idx extracts the top-$K_\rho(r)$ blocks from both steps. \idx quantifies temporal sparsity stability with two complementary metrics: the top-$K_\rho$ hit rate, which measures the overlap between the two top-$K_\rho$ sets, and JS-shift, which measures the Jensen-Shannon divergence between the normalized block-level attention distributions from $A_T$ and $A_{T-N}$. A higher top-$K_\rho$ hit rate and a lower JS-shift jointly indicate stronger temporal sparsity stability: the former captures whether the dominant KV cache blocks remain the same, while the latter captures whether the overall attention distribution shifts. If eligible candidates do not meet the source's release target and other requests must move, the scheduler falls back to conventional full-KV migration.

\subsection{Lightweight Block-level Attention Extension}
\label{sec:attention-weights-extension-for-flashattention}

\begin{algorithm}[t]
\footnotesize
\renewcommand{\algorithmiccomment}[1]{\hfill $\triangleright$ #1}
\newcommand{\GreenColorLine}[1]{
\hspace{-0.03\linewidth}\colorbox{green!30}{\makebox[0.99\linewidth][l]{#1}}}
\newcommand{\RedColorLine}[1]{
\hspace{-0.03\linewidth}\colorbox{red!30}{\makebox[0.99\linewidth][l]{#1}}}
\caption{Extension for FlashAttention}
\label{alg:extension_fa}
\begin{algorithmic}[1]
\REQUIRE Matrix $Q \in \mathbb{R}^{1 \times d}$, Matrices $K, V \in \mathbb{R}^{N \times d}$, block sizes $B_{c}$.
\STATE Divide $K$, $V$ into $T_{c} = \left\lceil N/B_{c}\right\rceil$ blocks, of size $B_{c} \times d$ each.
\STATE Load $Q$ from HBM to on-chip SRAM. 
\STATE On chip, initialize $O_{0} = (0)_{1 \times d} \in \mathbb{R}^{1 \times d}$, $l_{0} = 0$ and $m_0 = -\infty$.
\STATE $ \colorbox{red!30}{Initialize $W = (0)_{1 \times T_{c}} \in \mathbb{R}^{1 \times T_{c}}$}$. \hfill \COMMENT{prefix-normalized block ratios}
\FOR{ $1 \leq i \leq T_{c}$}
\STATE Load $K_{i}$, $V_{i}$ from HBM to on-chip SRAM.\label{alg:extension_fa_5}
\STATE On chip, compute $S_{i} = QK_{i}^{T} \in \mathbb{R}^{1 \times B_{c}}$\label{alg:extension_fa_6}
\STATE On chip, compute $m_{i} = max(m_{i-1}, max(S_{i}))$, $\tilde{P}_{i} = e^{S_{i} - m_{i}} \in \mathbb{R}^{1 \times B_{c}}$\label{alg:extension_fa_7}
\STATE On chip, compute $P_{i} = sum(\tilde{P}_{i})$, $l_{i} = e^{m_{i-1} - m_{i}}l_{i-1} + P_{i}$
\STATE \colorbox{red!30}{On chip, compute $W[i] = P_{i} / l_{i}$}\label{alg:extension_fa_9}
\STATE On chip, compute $O_{i} = diag(e^{m_{i-1}-m_{i}})O_{i-1} + \tilde{P}_{i}V_{i}$
\ENDFOR 
\STATE On chip, compute $O = l_{T_{c}}^{-1}O_{T_{c}}$
\STATE Write $O$ and \colorbox{red!30}{$W$} to HBM.
\STATE \colorbox{green!30}{Convert prefix-normalized ratios into global block-level weights:}
\STATE \colorbox{green!30}{$R_{T_c+1} = 1$}
\FOR{$i = T_c$ \textbf{down to} $1$}
    \STATE \colorbox{green!30}{$A_i = W_i \cdot R_{i+1}$}
    \STATE \colorbox{green!30}{$R_i = R_{i+1} \cdot (1-W_i)$}
\ENDFOR

\end{algorithmic}
\end{algorithm}

\sys requires attention statistics to identify the stable critical KV cache for near-term decoding. However, FlashAttention processes attention in SRAM-resident tiles and avoids writing the full attention matrix back to HBM. Directly exposing token-level attention weights would therefore defeat its IO-aware design by reintroducing large HBM-SRAM data movement. Instead, \sys extracts a block-level statistic: the sum of attention weights assigned to each block of KV cache. As shown in \algref{alg:extension_fa}, FlashAttention streams $K$ and $V$ blocks through on-chip SRAM, computes the pre-softmax logits $S_i=QK_i^\top$, and updates the online safe-softmax statistics, including the running maximum $m_i$ and normalization term $l_i$. These statistics allow FlashAttention to update the output incrementally without materializing the full attention matrix.

Our key observation is that the online-softmax update already maintains sufficient statistics for deriving block-level attention weights. Because the running maximum and normalization term are updated as KV blocks are processed, the unnormalized attention contribution of a block under the current maximum cannot be directly interpreted as its final attention weights under the global softmax. \algref{alg:extension_fa} therefore records a prefix-normalized block-level ratio instead. Specifically, it adds a buffer $W$ and records one scalar after each block is processed, using the ratio in Line~\ref{alg:extension_fa_9}. Here, $P_i$ denotes the unnormalized attention contribution of the current block under the current safe-softmax maximum, and $l_i$ is the normalization term over the prefix ending at block $i$. Thus, $W_i$ captures the fraction of prefix attention weights assigned to the current block.

Because $W_i$ is prefix-normalized, \sys reconstructs the final global attention weights of each KV block by applying a reverse suffix-product scan to the ratios recorded during the forward FlashAttention pass. The scan starts with $R_{T_c+1}=1$. For $i=T_c,\ldots,1$, the suffix factor is
\begin{equation}
R_{i+1} = \prod_{j=i+1}^{T_c}(1-W_j), \qquad 1 \le i \le T_c.
\label{eq:suffix-factor}
\end{equation}
The scan computes $A_i=W_i R_{i+1}$ before updating $R_i=R_{i+1}(1-W_i)$. The empty product gives $A_{T_c}=W_{T_c}$. Substituting $W_j=P_j/l_j$ and using the online-softmax update yields
{\allowdisplaybreaks\begin{align}
A_i
&= W_i \prod_{j=i+1}^{T_c}(1-W_j)
 = \frac{P_i}{l_i}
   \prod_{j=i+1}^{T_c}\left(1-\frac{P_j}{l_j}\right) \notag \\
&= \frac{P_i}{l_i}
   \prod_{j=i+1}^{T_c}\frac{e^{m_{j-1}-m_j}l_{j-1}}{l_j} \notag \\
&= \frac{P_i e^{m_i-m_{T_c}}}{l_{T_c}}
 = \frac{\sum e^{S_i-m_{T_c}}}{l_{T_c}}.
\label{eq:block_weight_reconstruction}
\end{align}
}Thus, $A_i$ is exactly the sum of attention weights assigned to block $i$ under the final global maximum $m_{T_c}$ and normalization term $l_{T_c}$. The reverse scan visits each block once and therefore incurs only $O(T_c)$ post-processing cost. FlashAttention can also use Split-KV execution, which partitions the KV cache across multiple splits for parallel decoding on long contexts. \sys handles this case similarly: it first reconstructs block-level attention-weight sums within each split, and then reweights them using per-split log-sum-exp values. The derivation in \appref{app:split-kv-normalization} numbers blocks from zero, mapping $i$ to $i-1$.

\sys preserves FlashAttention's IO-aware execution path because the kernel only maintains a block-level ratio buffer $W$ and writes one scalar per block. This design also naturally fits PagedAttention: in our setting, each block spans several KV cache pages, so the extracted block-level signal can be mapped to page-level KV cache management without changing the underlying layout. Finally, \sys performs the global reconstruction only when triggering migration, rather than at each decoding step, and can further reduce overhead by collecting block-level statistics only from several layers used by the migration policy.

\section{Implementation}
\label{sec:implementation}
We implement \sys on top of Llumnix and a modified vLLM runtime. Our implementation extends the original system in three aspects: progressive KV cache migration, migration scheduling with attention statistics, and memory management. For a fair comparison with Llumnix, our evaluation uses the same vLLM version as Llumnix. 

\parab{Progressive KV Cache Migration.}
We extend Llumnix's migration coordinator and vLLM's scheduler/block manager to support progressive migration. The coordinator reads vLLM block tables, obtains the critical KV blocks selected by \idx, and transfers them through \sys's migration backend using Gloo or NCCL with a configurable transfer buffer. To support destination-side execution with partial KV cache, we add migration-aware block-table operations to vLLM. Pre-handoff blocks are installed into destination-side block tables during handoff, while later refill batches are received into temporary block tables and merged into the running request state only at engine-step boundaries.

\parab{Attention Statistics Collection.}
To collect the statistics needed by \idx, we extend vLLM's FlashAttention decoding path to return compact attention statistics together with normal decoding outputs. The exported statistics include split-level log-sum-exp values and block-level attention ratios. These values allow \sys to reconstruct block-level attention weights without materializing token-level attention weights.

\parab{Memory Management.}
We add partial KV cache release support to vLLM's block manager. After each successful transfer batch, the source releases only the migrated KV cache blocks, rather than waiting for the entire request to finish migration. Since partial release can change the source-side block-table layout, the coordinator maintains logical-to-physical block mappings throughout migration. These mappings ensure that subsequent transfer and release operations can still locate the correct KV cache blocks after earlier partial releases.

\section{Evaluation}
\label{sec:evaluation}

We organize the evaluation around four questions. 
(1) Does \sys reduce handoff latency and migration-time memory footprint~(\secref{subsec:progressive-migration-efficiency})?
(2) Does \idx preserve generation quality by selecting migration-friendly requests~(\secref{subsec:progressive-migration-efficiency})?
(3) What system-level benefits does \sys provide~(\secref{subsec:system-level-benefits})?
(4) What design tradeoffs and overheads does \sys introduce~(\secref{subsec:deep-dive})?

\subsection{Experimental Setup}
\label{sec:experiments_setup}
\parab{Testbed.}
Our primary testbed is a 24-GPU cluster equipped with NVIDIA RTX~3090 GPUs~(24~GB), interconnected through 100~Gbps RDMA networks. We partition the GPUs into multiple serving instances according to the tensor-parallel configuration of each model. We compare \sys with existing baselines across multiple migration and system-level serving scenarios, using Gloo and NCCL as the communication backends unless otherwise specified.

\parab{Models and Workloads.}
On this cluster, we evaluate \sys using two model families with different scales: Mistral-7B-v0.3~\cite{mistral7binstructv03} and Qwen2.5-32B~\cite{qwen2.5}. All experiments are conducted with FP16 precision by default. For general conversational workloads, we use the public ShareGPT dataset. For long-context requests, we use Multi-News and GovReport. In end-to-end serving experiments, we combine ShareGPT and Multi-News to form a hybrid-length workload. Following prior work~\cite{Llumnix,DistServe}, we simulate request arrivals using a Poisson process and vary the queries per second~(QPS) to control the request arrival rate. Higher QPS corresponds to heavier system load.

\parab{Baselines.}
We compare \sys with Llumnix~\cite{Llumnix} and vLLM~\cite{vLLM}. For a fair comparison, all three systems use the same initial dispatch policy, which assigns incoming requests according to the GPU memory load of each serving instance. The comparison therefore isolates the effect of runtime rescheduling and migration mechanisms.

\parab{A800 Experiments.}
For the additional experiments, we use a server with eight NVIDIA A800-SXM4 GPUs (80~GB each), NVLink between GPUs, and four 200~Gbps InfiniBand ports with RDMA support. The memory-footprint experiments run Qwen2.5-32B on two of these GPUs, with one serving instance per GPU. For the mathematical reasoning workload, we serve DeepSeek-R1-Distill-Qwen-14B in FP16 with eight single-GPU replicas. Each replica allows up to 64 concurrent sequences and uses a GPU memory utilization setting of 0.60. All three systems enable CUDA Graph execution and use synchronous output processing. Each run serves 500 MATH-500 requests, with generation ending naturally or at 16,384 output tokens. Across our serving experiments, the systems use the same vLLM version and receive the same request sequence and arrival schedule for each workload and QPS setting.

\parab{\idx Configuration.}
We use the same \idx stability criterion across all models and datasets: top-$K$ hit rate $\ge 0.60$ and JS-shift $\le 3\%$. Temporal stability is evaluated by comparing attention statistics 16 decoding iterations apart.

\subsection{Progressive Migration Efficiency}
\label{subsec:progressive-migration-efficiency}
We first evaluate the migration behavior of \sys in isolation. This set of experiments studies whether progressive KV cache migration can reduce handoff latency and migration-time memory footprint while preserving generation quality. Here, we define handoff latency as the time from migration trigger to request handoff, \ie, when request ownership moves to the destination, decoding resumes there, and the source can start releasing the migrated KV cache.

\begin{figure}[t]
    \centering
    \includegraphics[width=0.47\textwidth]{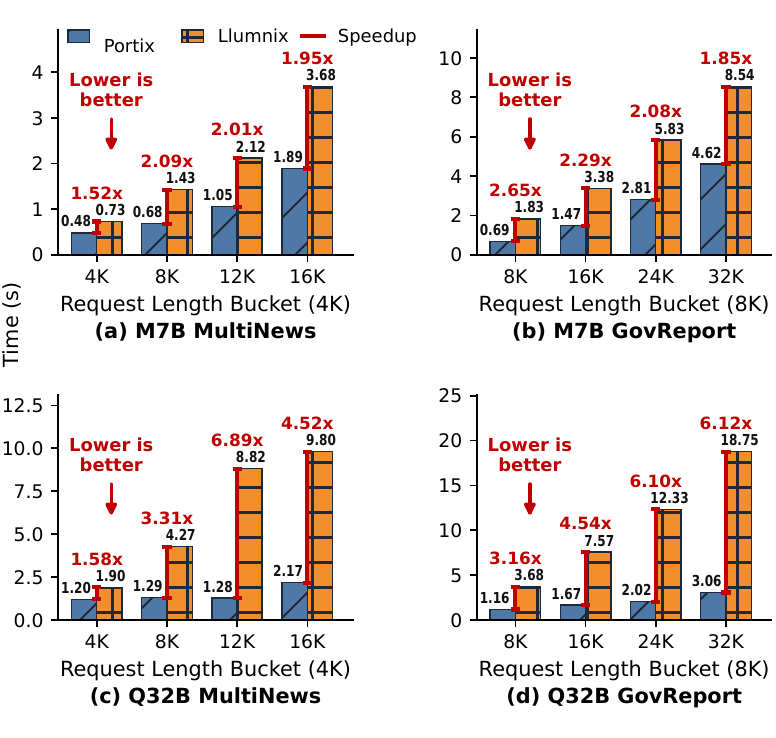}

    \caption{Migration latency across models and datasets. \sys and Llumnix are compared on Multi-News and GovReport using Mistral-7B and Qwen2.5-32B.}
    \label{fig:migration_latency}
\end{figure}
\parab{Handoff Latency.}
We deploy Mistral-7B-v0.3 and Qwen2.5-32B on two serving instances, using tensor parallelism of 2 and 4, respectively. For each model, we trigger migration for running requests between the source and destination instances. The requests are sampled from Multi-News and GovReport, which represent long-context workloads with substantially longer input sequences. Unless otherwise specified, \idx selects critical KV cache blocks using an attention-weight coverage threshold of $\rho=0.7$. During serving, KV cache transfer runs with lower priority than model execution, so handoff can be slower than the standalone transfer measurements in the motivation. The results are shown in \figref{fig:migration_latency}. \sys consistently achieves lower handoff latency than Llumnix across all settings. For Mistral-7B, \sys achieves up to 2.09$\times$ and 2.65$\times$ lower handoff latency on Multi-News and GovReport, respectively. The improvement becomes more pronounced for Qwen2.5-32B, where~\sys reduces handoff latency by up to 6.89$\times$ and 6.12$\times$ on the two workloads. For Qwen2.5-32B in the 32K GovReport bucket, handoff takes 18.75~s with Llumnix and 3.06~s with \sys. Decoding resumes at handoff while \sys continues to transfer the remaining KV cache; matched single-request profiling confirms that both systems achieve nearly identical effective transfer bandwidth and total migration duration, showing that the speedup comes from early handoff and source release rather than faster underlying transmission (\appref{app:refill-dynamics}, \tabref{tab:supp-breakdown}). Larger models generate substantially larger KV cache states, increasing the cost of live migration and leaving more room for progressive migration to reduce handoff latency. The performance gap also increases with longer request lengths, indicating that \sys is especially effective for long-context requests.

\parab{Historical KV Available During Refill.}
To measure how long decoding uses a partial history, we traced a 32K-context Mistral-7B request (TP=2, NCCL) starting from destination-side handoff completion, at which point 20.46\% of the historical KV cache was available. The first refill batch raised availability to 40.54\% after 21 decoding steps (0.667~s), and the destination recovered 100\% of the historical cache after 88 steps (1.970~s). Across the eight-A800 serving runs (4--7~QPS), the first refill batch added 19.5--25.2\% of historical KV after 12.8--14.8 steps on average, and full refill completed in 24.4--44.0 steps on average (\appref{app:refill-dynamics} details both the single-request trace and multi-load refill progress in \tabref{tab:supp-trace} and \tabref{tab:supp-refill}).

The 16-step interval between the attention snapshots used by \idx screens recent stability before handoff rather than bounding how long a request can decode with partial history. Progressive refill incrementally expands historical context during decoding; if attention shifts to a block still in transit, \sys retains the established refill order without online block re-selection or fallback. Later batches influence subsequent tokens, whereas tokens already generated or streamed are not revised. Slower transfers thus prolong exposure to missing history and delay source-memory release.

\begin{figure}[t]
    \centering
    \includegraphics[width=\linewidth]{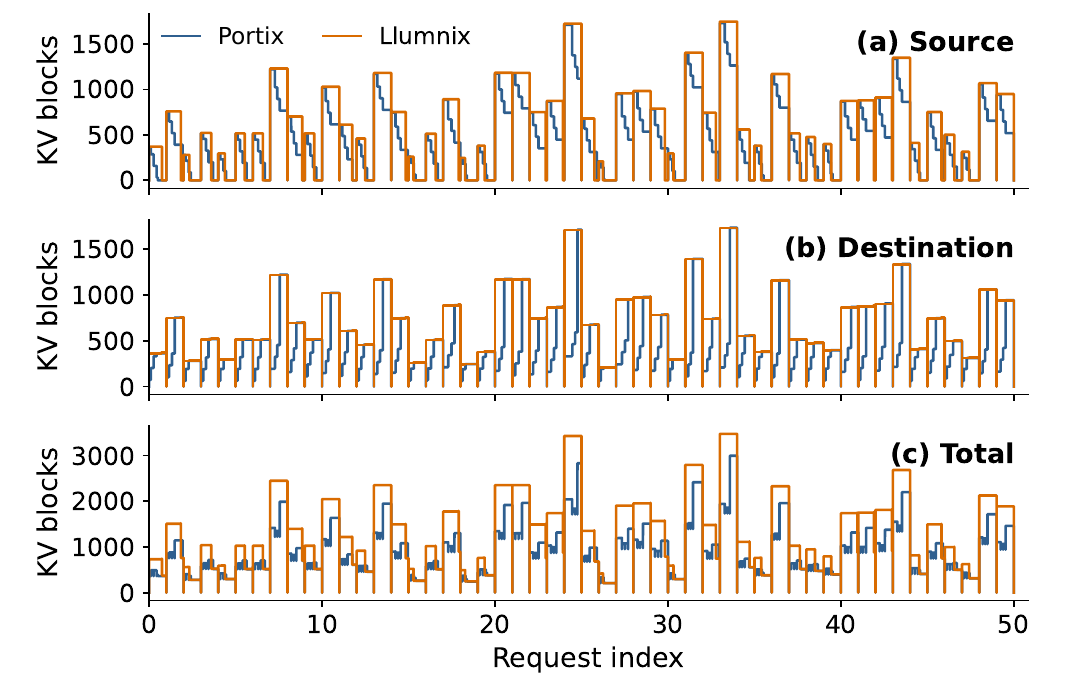}
    \caption{Per-request KV cache memory footprint for 50 Qwen2.5-32B requests on GovReport (RTX~3090 / Gloo).}
    \label{fig:migration_memory}
\end{figure}
\parab{Memory Footprint.}
We measure the number of occupied KV cache blocks at the source and destination during migration. On the RTX~3090 testbed with Qwen2.5-32B on GovReport~(\figref{fig:migration_memory}), \sys lowers the mean source-side and destination-side footprints by 23.74\% and 35.32\%, respectively, reducing the overall migration-time KV cache footprint by about 30\% because progressive release reclaims transferred source blocks without duplicating the full cache. In a matched 10~s per-request comparison across GPU platforms and transfer backends, \sys similarly reduces total KV cache occupancy by 29.00\% on RTX~3090 with Gloo, and by 25.57\% and 32.56\% on A800 with Gloo and NCCL across 194 matched requests per backend (\appref{app:migration-memory} provides the full summary in \tabref{tab:migration_memory} and per-request A800 breakdowns).

\begin{figure*}[t]
    \centering
    \includegraphics[width=0.96\textwidth]{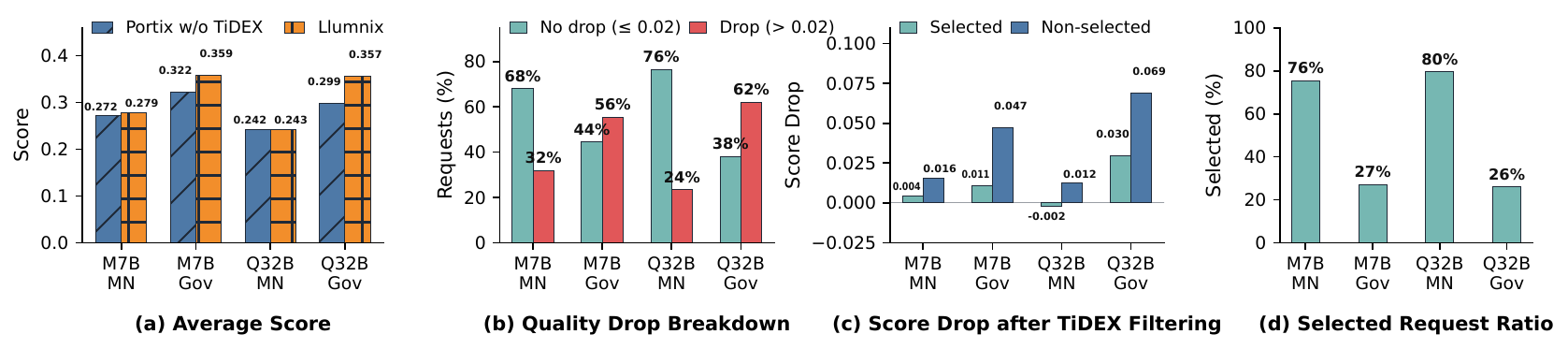}

    \caption{Generation quality and \idx filtering across models and datasets. (a) compares the average generation scores of \sys without \idx and Llumnix. (b) shows the fraction of requests with different quality drops. (c) reports the score drop of selected and non-selected requests by \idx-based policy. (d) reports the ratio of selected requests.}
    \label{fig:migration_scores}
\end{figure*}
\parab{Generation Quality.}
We also evaluate how progressive migration affects generation quality and whether \idx can identify migration-friendly requests. As shown in \figsubref{fig:migration_scores}{a}, applying progressive migration without \idx can lead to quality loss on certain workloads. For example, on Mistral-7B with Multi-News, the average score decreases from 0.279 to 0.272, while on Qwen2.5-32B with GovReport, it decreases from 0.357 to 0.299. This suggests that progressive migration should not be applied indiscriminately, since some requests are more sensitive to partial KV cache execution than others. \figsubref{fig:migration_scores}{b} further reports the fraction of requests that remain unaffected by progressive migration. Using a score-drop threshold of 0.02, the fraction of unaffected requests reaches 68\% on Mistral-7B with Multi-News and 38\% on Qwen2.5-32B with GovReport. This indicates that progressive migration is feasible for a substantial subset of requests, giving the scheduler enough migration-friendly candidates to choose from.

\figsubref{fig:migration_scores}{c} shows that \idx effectively separates requests with different quality risks. Across workloads, requests not selected by \idx exhibit larger score drops than selected requests. For example, on Mistral-7B with GovReport, the average score drop of non-selected requests is 0.047, compared with only 0.011 for selected requests. \figsubref{fig:migration_scores}{d} reports the fraction of requests selected by \idx under each workload. The selected fractions show that \idx can find migration candidates across different model--workload settings, indicating that migration-friendly requests are not isolated cases. Together, these results show that \idx can efficiently identify requests that are more suitable for progressive migration.

\parab{Quality of Migrated Requests During Serving.}
The offline selection experiment measures quality when migration is forced on eligible requests; for instance, on Qwen2.5-32B with GovReport, 26\% of requests passed the \idx filter with a mean ROUGE-L drop of 0.030 (\figref{fig:migration_scores}). During online serving, however, the scheduler migrates only enough eligible requests to relieve memory pressure. Across three 500-request Qwen2.5-32B/GovReport serving runs, only 5--6 requests (1.0--1.2\%) migrated per run: mean workload ROUGE-L was 0.357424 for \sys versus 0.357449 for vLLM, keeping the relative workload-wide difference below 0.04\% in every run (per-run overall and migrated-subset scores are reported in \appref{app:govreport-serving-quality}, \tabref{tab:supp-gov}).

For the long-output reasoning workload (\secref{app:reasoning-evaluation}), we ran DeepSeek-R1-Distill-Qwen-14B on MATH-500 using eight A800 GPUs. Each system served three runs of 500 requests at each load from 4 to 7~QPS. We scored final answers by mathematical equivalence to the reference. Each workload accuracy in \tabref{tab:supp-math} pools 1,500 instances per system and load. The migrated subset counts each question separately each time it migrated and pairs it with the same question in the corresponding vLLM run.

\begin{table}[tbp]
\centering
\caption{MATH-500 final-answer accuracy on eight A800 GPUs, over the full workload and on matched migrated instances.}
\label{tab:supp-math}
\small
\setlength{\tabcolsep}{4pt}
\begin{tabular}{@{}lrrrrr@{}}
\toprule
QPS & \shortstack{Overall\\vLLM} & \shortstack{Overall\\Portix} & \shortstack{Migrated\\count} & \shortstack{Migrated\\vLLM} & \shortstack{Migrated\\Portix} \\
\midrule
4 & 94.27\% & 95.07\% & 71 & 92.96\% & 94.37\% \\
5 & 95.20\% & 94.67\% & 68 & 88.24\% & 88.24\% \\
6 & 95.00\% & 94.07\% & 78 & 84.62\% & 85.90\% \\
7 & 94.73\% & 94.73\% & 102 & 97.06\% & 96.08\% \\
\midrule
All & -- & -- & 319 & 91.22\% & 91.54\% \\
\bottomrule
\end{tabular}
\end{table}

The workload-wide accuracy difference (\sys minus vLLM) ranged from $-0.93$ to $+0.80$ percentage points across loads. Of the same 319 migrated instances, \sys answered 292 correctly (91.54\%) and vLLM answered 291 correctly (91.22\%). Different reasoning paths can arrive at the same final answer, so this comparison leaves the frequency and severity of intermediate token divergence unmeasured.

\subsection{System-level Benefits}
\label{subsec:system-level-benefits}

We next evaluate how \sys improves multi-instance serving at the system level. We first isolate two representative rescheduling scenarios: defragmentation, where migration helps reclaim fragmented KV cache memory, and load balancing, where migration redistributes running requests across instances. These scenarios explain how progressive migration translates into specific system benefits. We then evaluate \sys in a high-load end-to-end serving setup to examine whether these benefits carry over to multi-instance serving.
\begin{figure*}[t]
    \centering
    \includegraphics[width=0.96\textwidth]{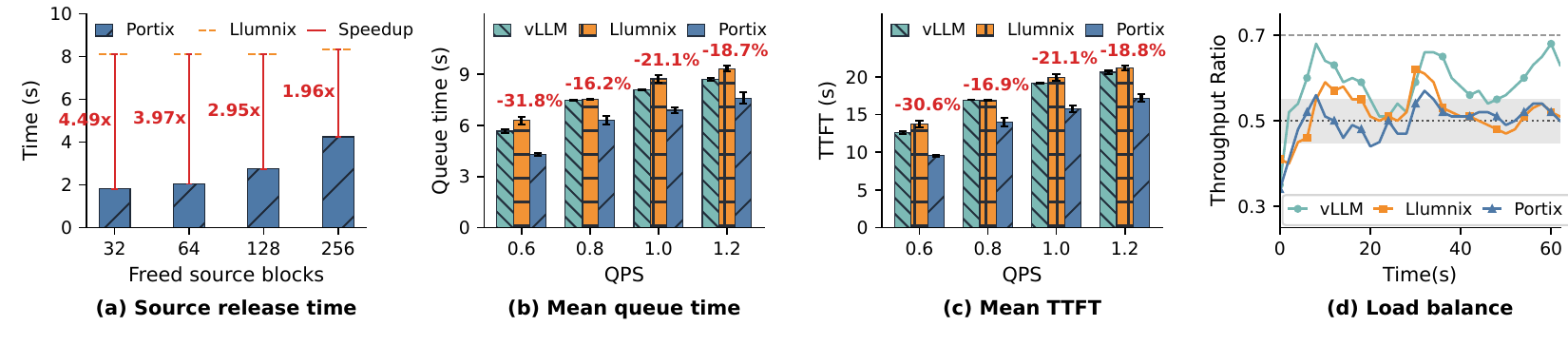}

\caption{System-level benefits under defragmentation and load imbalance.
  (a)--(c) show the defragmentation scenario: source-side memory release time, queueing time, and TTFT.
  (d) shows the load-imbalance scenario: throughput ratio over time.}
    \label{fig:defrag}
\end{figure*}
\subsubsection{Defragmentation}

We evaluate whether \sys can improve memory reclamation and serving latency under a defragmentation scenario. \figsubref{fig:defrag}{a} reports the time required to release a target number of source-side KV cache blocks, capturing the efficiency of defragmentation. \sys releases source-side memory substantially earlier than Llumnix, achieving 1.96--4.49$\times$ faster release across different target sizes. This shows that \sys can make KV cache memory available earlier during migration, thereby improving defragmentation efficiency.

Higher defragmentation efficiency directly affects serving latency, because faster source-side memory reclamation allows waiting requests to be admitted earlier. \figsubref{fig:defrag}{b} and \figsubref{fig:defrag}{c} further show this impact on serving latency. We focus on a serving scenario where one of the instances becomes highly loaded, while the cluster still has sufficient aggregate memory capacity. We compare vLLM, Llumnix, and \sys in terms of how effectively they reduce queueing latency on the overloaded instance. \sys reduces queueing time by 16.2--31.8\% and TTFT by 16.9--30.6\% across different QPS settings. These results demonstrate that earlier source-side memory reclamation translates into lower queueing latency and TTFT, improving serving efficiency under memory pressure.

\subsubsection{Load Balancing}
We evaluate whether \sys can maintain balanced throughput under a load-imbalanced serving scenario. We use the throughput ratio as the key metric, defined as the fraction of total output throughput contributed by one serving instance. Since the experiment involves two instances, the ideal ratio is 0.5, and we define the stable region as 0.45--0.55. As shown in \figsubref{fig:defrag}{d}, \sys keeps the throughput ratio closer to the stable region than both Llumnix and vLLM. Around 5s and 35s, the workload introduces visible load imbalance. vLLM exhibits sustained throughput skew after these imbalance events, while Llumnix adjusts slowly and with larger fluctuations. In contrast, \sys quickly responds by rescheduling running requests, allowing the system to maintain a more stable throughput ratio. These results show that \sys provides more effective load balancing in multi-instance serving.

\begin{figure}[t]
    \centering
    \includegraphics[width=\linewidth]{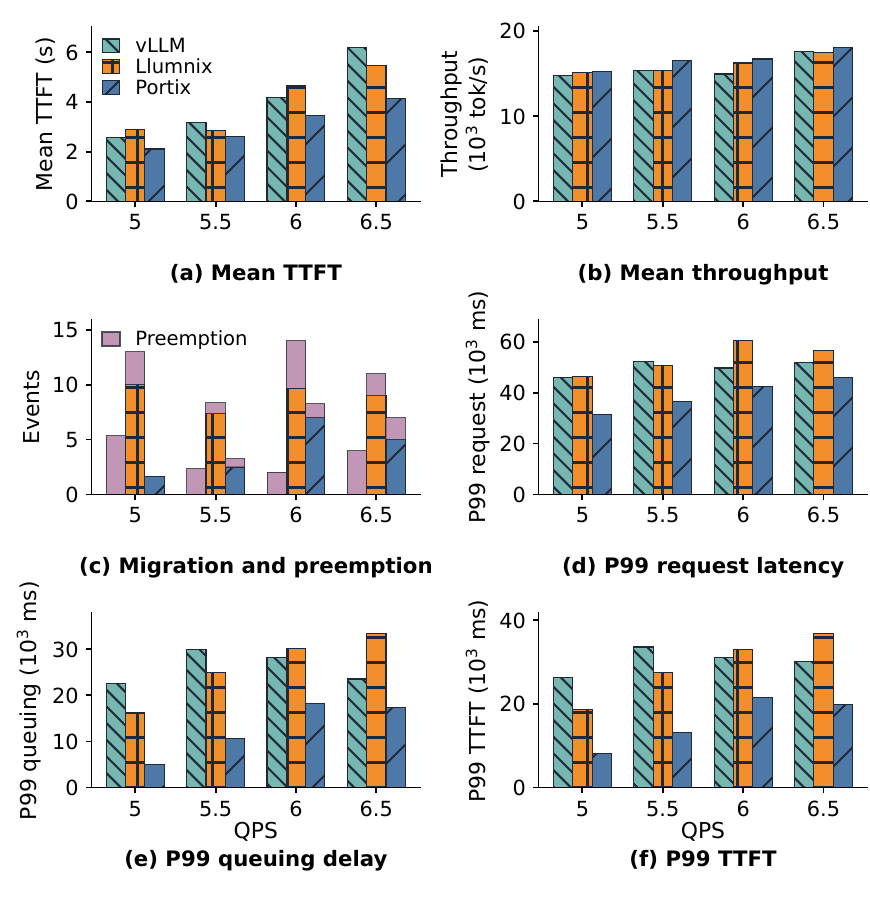}

    \caption{End-to-end performance under different QPS.}
    \label{fig:e2e_evaluation}
\end{figure}
\subsubsection{End-to-End Serving}
After isolating the benefits of defragmentation and load balancing, we evaluate \sys in an end-to-end serving setup where multiple sources of runtime pressure interact. We launch 24 inference instances with the Mistral model on the 24-GPU cluster and use NCCL as the migration transfer backend. We issue 500 requests under different QPS settings. \figref{fig:e2e_evaluation} reports the end-to-end serving results. As QPS increases and the cluster experiences heavier and burstier load, \sys shows clearer advantages by redistributing runtime resource pressure through migration. When QPS reaches 6.5, \sys reduces mean TTFT by 32.9\% compared with vLLM and by 24.0\% compared with Llumnix. \sys also slightly improves throughput under high load. Migrating about 1\% of requests brings a 3.7\% throughput improvement, indicating that lightweight runtime migration can improve GPU utilization. The scheduling breakdown in \figsubref{fig:e2e_evaluation}{c} further shows that \sys triggers significantly fewer preemptions than Llumnix and vLLM. Although preemption remains difficult to avoid under high load, \sys shifts part of the scheduling burden from preemption to migration. 

The system-level gains mainly come from reducing the delay of queued requests and shortening the long latency of preempted requests. Since migration is triggered for only a small fraction of requests, its impact is concentrated on requests affected by queueing and preemption; we therefore examine P99 latency to capture these tail-latency benefits. \sys reduces P99 request latency, P99 queueing latency, and P99 TTFT by 27.1\%, 53.5\%, and 47.3\% on average compared with Llumnix, respectively. Even though \sys still triggers preemption under very high load~(6.5 QPS), migration can free memory in time to quickly re-admit preempted requests. This reduces the time that preempted requests spend waiting for memory and therefore lowers their end-to-end latency.

\subsubsection{End-to-End Serving on MATH-500}
\label{app:reasoning-evaluation}

We evaluate how migration affects time to first token (TTFT) and preemptions for DeepSeek-R1-Distill-Qwen-14B on MATH-500. We run vLLM, Llumnix, and \sys on eight single-GPU A800 instances at 4, 5, 6, and 7~QPS. Each run serves 500 requests with Poisson arrivals. \tabref{tab:reasoning-evaluation} summarizes the serving latency and preemption counts across loads.

\begin{table}[tbp]
    \centering
    \caption{MATH-500 on eight A800 GPUs. P99 TTFT reports the 3-run mean $\pm$ sample SD; Mean TTFT and preemptions report per-run means. Both TTFT columns are in seconds.}
    \label{tab:reasoning-evaluation}
    \begingroup
    \small
    \setlength{\tabcolsep}{5pt}
    \begin{tabular}{@{}llrrr@{}}
\toprule
QPS & System & P99 TTFT & Mean TTFT & Preemptions \\
\midrule
\multirow{3}{*}{4} & vLLM & 3.994 $\pm$ 1.391 & 0.726 & 40.0 \\
 & Llumnix & 9.380 $\pm$ 1.624 & 1.542 & 0.3 \\
 & \sys & 1.275 $\pm$ 0.311 & 0.224 & 0.0 \\
\midrule
\multirow{3}{*}{5} & vLLM & 5.133 $\pm$ 0.497 & 0.737 & 33.5 \\
 & Llumnix & 5.180 $\pm$ 0.859 & 0.920 & 0.0 \\
 & \sys & 2.276 $\pm$ 0.438 & 0.342 & 0.0 \\
\midrule
\multirow{3}{*}{6} & vLLM & 7.118 $\pm$ 1.714 & 1.308 & 94.0 \\
 & Llumnix & 5.928 $\pm$ 0.850 & 1.027 & 3.0 \\
 & \sys & 0.902 $\pm$ 0.144 & 0.212 & 1.0 \\
\midrule
\multirow{3}{*}{7} & vLLM & 4.874 $\pm$ 1.048 & 0.782 & 55.0 \\
 & Llumnix & 2.105 $\pm$ 0.186 & 0.404 & 1.0 \\
 & \sys & 1.055 $\pm$ 0.285 & 0.236 & 0.0 \\
\bottomrule
\end{tabular}
    \endgroup
\end{table}

\sys lowers both mean and P99 TTFT at every tested load. Relative to vLLM and Llumnix, respectively, P99 TTFT falls by 55.7--87.3\% and 49.9--86.4\%, and mean TTFT falls by 53.6--83.8\% and 41.6--85.5\%. Long generations continue to accumulate KV cache, making timely source-side release particularly relevant to admission and preemption. At 6~QPS, for example, \sys averages one preemption per run, compared with 94 for vLLM and three for Llumnix. At the other three loads, \sys serves the workload without preemptions.

\subsubsection{Tail Latency and Heavy Migration Demand}
\label{subsec:repeated-tail-latency}
Because only about five observations fall in the slowest one percent of a 500-request run, we verified P99 TTFT stability across repeated trials on both platforms (\appref{app:repeated-tail-latency}). Across three runs per load on the 24$\times$RTX~3090 mixed workload (\tabref{tab:supp-tail-three}), \sys achieved the lowest mean P99 TTFT at every load while substantially curbing run-to-run variance (at 6.5~QPS, sample SD dropped from 26.007~s under Llumnix to 9.287~s under \sys). Across ten additional 500-request trials per setting on 8$\times$A800 MATH-500 (\tabref{tab:supp-tail-ten}), \sys again achieved the lowest mean P99 TTFT at all loads (sample SD 0.336--0.893~s), reducing mean P99 TTFT by 59.1--76.2\% relative to the faster baseline at each load.

\parab{Limits Under Heavy Migration Demand.}
Across the settings in \figsubref{fig:migration_scores}{d}, 26--80\% of requests passed the \idx stability check. About 1\% of requests actually migrated in the 24-GPU mixed workload. An ineligible request can remain on the source when moving other requests releases enough memory. If pressure persists, the scheduler reassesses the release target and can use conventional full-KV migration when an unsuitable request must move. We expect the advantage over Llumnix to shrink as more moves require a full transfer. Once destinations run out of spare capacity, preemption can still occur. The experiments do not quantify performance under sustained cluster-wide migration pressure.

\subsection{Deep-Dive}
\label{subsec:deep-dive}
Here, we examine the attention-weight coverage threshold and overheads of extended attention kernel in more detail.
\subsubsection{Attention-Weight Coverage}
\label{subsubsec:attention-weight-coverage}
\begin{figure}[t]
    \centering
    \includegraphics[width=0.4\textwidth]{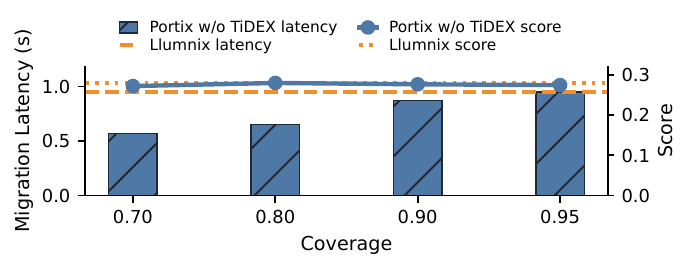}

    \caption{Impact of coverage threshold on migration.}
    \label{fig:attention_coverage}
\end{figure}

This experiment highlights the latency--quality tradeoff controlled by the coverage threshold, as shown in \figref{fig:attention_coverage}. Using Mistral-7B on 200 Multi-News requests, we trigger migration at approximately the same decoding step. To isolate the effect of the coverage threshold, we disable \idx-based request filtering and apply progressive migration directly. As the coverage threshold decreases from 95\% to 70\%, \sys migrates fewer KV cache blocks before handoff, reducing average handoff latency from 0.95s to 0.57s. Across thresholds, mean ROUGE-L ranges from 0.272 to 0.280, compared with 0.279 for Llumnix. Compared with the page-level analysis in the motivation, this block-level evaluation reflects the actual migration granularity of \sys: achieving 95\% coverage can still require transferring many KV cache blocks before handoff, whereas 70\% coverage substantially reduces the pre-handoff KV cache transfer while maintaining stable generation quality.

\begin{figure}[t]
    \centering
    \includegraphics[width=0.4\textwidth]{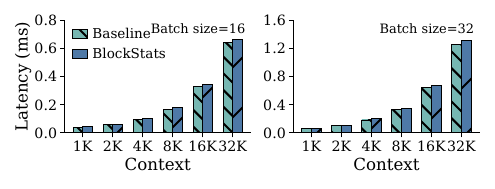}

    \caption{Latency overhead of Portix.}
    \label{fig:block_stats_latency}
\end{figure}

\subsubsection{System Overhead}
\label{subsubsec:system-overhead}
We evaluate the overhead of \sys from two perspectives: attention-kernel latency and TPOT. For the attention-kernel measurement, we use the model configuration of Mistral-7B-v0.3 to construct realistic attention computation configurations. As shown in \figref{fig:block_stats_latency}, the BlockStats-extended kernel adds negligible latency overhead over the vanilla FlashAttention kernel across different batch sizes and context lengths, with an average overhead of 0.014~ms per attention computation. We further measure TPOT overhead with context lengths ranging from 1K to 32K. \sys introduces small TPOT overhead; for example, the overhead remains around 0.33~ms at 32K context length as \sys collects block-level statistics only from selected layers. This indicates that the additional statistics computation has limited impact on the decoding path.

\section{Discussion}
\label{sec:discussion}
\sys provides progressive migration as a runtime primitive for moving active LLM requests across serving instances. This primitive can support other scenarios.

\parab{RL Rollout.}
RL rollout workloads~\cite{sheng2024hybridflow, mei2025real} can suffer from imbalance because some workers finish early while others continue serving long generations with large KV cache states. Progressive KV cache migration offers a complementary mechanism to asynchronous execution: it can move ongoing rollout requests across workers, rebalancing active generations without waiting for them to complete. This makes \sys potentially useful for improving rollout efficiency.

\parab{Decode-to-Prefill Reconfiguration.}
\sys can also support dynamic resource reconfiguration in prefill--decode disaggregated serving. When traffic shifts, a decode instance may need to be converted into a prefill instance, but active decode requests and their KV cache states can delay this transition. Progressive migration can quickly hand off these requests to other decode instances.

\section{Related Work}
\label{sec:related_works}

\parab{Inference Serving.}
vLLM introduces PagedAttention~\cite{vLLM}, which manages the KV cache in pages to effectively reduce memory fragmentation on a single machine. Multi-instance serving additionally requires efficient allocation of resources across instances. SYMPHONY~\cite{SYMPHONY} migrates KV caches across turns for multi-turn workloads. DistServe separates the prefill and decoding phases to reduce interference and improve goodput under latency constraints~\cite{DistServe}. Step-3 decouples Attention and Mixture-of-Experts~(MoE) computations across multiple instances~\cite{step3system}. Llumnix~\cite{Llumnix} supports runtime rescheduling through live migration, continuing source-side decoding during transfer but delaying handoff until the full KV cache is available. \sys focuses on this migration interval: it hands off decoding with a critical subset and incrementally releases source-side memory as the destination incorporates the remaining cache.

\parab{Sparsity.}
KV cache sparsity, compression, and offloading reduce the memory and data-access costs of LLM inference. FlexGen~\cite{FLEXGEN} targets throughput-oriented generative inference by combining offloading with compression of model weights and the KV cache. Alisa leverages sparsity in large models to tackle the challenges posed by oversized KV cache during single-instance inference~\cite{zhao2024alisa}. InfiniGen dynamically prefetches only important KV cache blocks, reducing fetch overhead and thereby enhancing overall performance~\cite{InfiniGen}. QUEST~\cite{QUEST} uses query-aware KV selection to reduce attention computation, while ShadowKV~\cite{ShadowKV} combines a low-rank key cache with sparse retrieval of offloaded KV cache. For progressive migration, the critical subset serves a different purpose: migration spans a short decoding window, during which the initially migrated KV cache must remain useful until refill completes. \sys therefore uses temporal sparsity stability to select requests and critical subsets for early handoff, with background refill restoring the remaining cache to provide timely source-side resource relief during runtime rescheduling.

\section{Conclusion}
In this paper, we present \sys, an LLM inference rescheduling system that improves the responsiveness of runtime request migration by decoupling request handoff from full KV cache transfer. \sys exploits temporal sparsity stability to identify stable critical KV cache blocks for early destination-side decoding, while progressively refilling the remaining KV cache and releasing source-side memory during migration. Our evaluation shows that \sys improves migration efficiency and delivers better serving performance.

\FloatBarrier
\bibliographystyle{portix-plain}
\bibliography{reference}

\section*{Appendix}
\appendix
\section{Derivation of Block-level Statistics}
\label{app:split-kv-normalization}

This appendix derives how Portix converts the prefix-normalized ratios recorded by the attention kernel into globally normalized block-level attention-weight sums. We first consider the regular non-split execution and then extend the derivation to split-KV execution.

\subsection{From Prefix-normalized Ratios to Global Block-level Weights}

Consider a single query and one attention head. Let the KV cache be divided into $T_c$ blocks, ordered from the earliest to the latest block. For block $i$, let $M_i$ denote its unnormalized attention-weight sum under the final safe-softmax semantics, i.e.,
\[
M_i = \sum_{t \in \mathcal{B}_i} \exp(s_t - m),
\]
where $\mathcal{B}_i$ is the set of tokens in block $i$, $s_t$ is the pre-softmax logit of token $t$, and $m$ is the maximum logit over the entire context. The final normalized attention-weight sum assigned to block $i$ is:
\[
A_i = \frac{M_i}{\sum_{k=0}^{T_c-1} M_k}.
\]

During online softmax, after the kernel processes block $i$, the normalization term corresponds to the prefix ending at block $i$. Portix records:
\[
W_i =
\frac{M_i}{\sum_{k=0}^{i} M_k}.
\]
Thus, $W_i$ is not directly the final global attention-weight sum. Instead, it is the fraction of the current prefix attention contributed by block $i$.

We now show how to recover $A_i$ from the recorded ratios $W_i$. By definition,
\[
1 - W_j
=
1 - \frac{M_j}{\sum_{k=0}^{j} M_k}
=
\frac{\sum_{k=0}^{j-1} M_k}{\sum_{k=0}^{j} M_k}.
\]
Therefore, for any block $i$,
\[
\prod_{j=i+1}^{T_c-1} (1-W_j)
=
\prod_{j=i+1}^{T_c-1}
\frac{\sum_{k=0}^{j-1} M_k}{\sum_{k=0}^{j} M_k}.
\]
This product telescopes:
\[
\prod_{j=i+1}^{T_c-1} (1-W_j)
=
\frac{\sum_{k=0}^{i} M_k}{\sum_{k=0}^{T_c-1} M_k}.
\]
Multiplying this suffix product by $W_i$ gives:
\[
W_i \prod_{j=i+1}^{T_c-1} (1-W_j)
=
\frac{M_i}{\sum_{k=0}^{i} M_k}
\cdot
\frac{\sum_{k=0}^{i} M_k}{\sum_{k=0}^{T_c-1} M_k}
=
\frac{M_i}{\sum_{k=0}^{T_c-1} M_k}.
\]
Hence,
\[
A_i =
W_i \prod_{j=i+1}^{T_c-1} (1-W_j).
\]

Portix implements this reconstruction using a reverse suffix-product scan. Let
\[
R_{T_c}=1,
\qquad
R_i = R_{i+1}(1-W_i).
\]
Then,
\[
R_{i+1} =
\prod_{j=i+1}^{T_c-1}(1-W_j),
\]
and therefore:
\[
A_i = W_i R_{i+1}.
\]
This scan visits each block once and incurs $O(T_c)$ post-processing cost.

\subsection{Extension to Split-KV Execution}

In split-KV execution, the KV context is partitioned into multiple splits. Let $s$ index a split, and let $T_s$ denote the number of blocks in split $s$. We denote the unnormalized attention-weight sum of block $i$ in split $s$ as $M_{s,i}$. The global block-level attention-weight sum should be:
\[
A_{s,i}
=
\frac{M_{s,i}}
{\sum_{s'} \sum_{k=0}^{T_{s'}-1} M_{s',k}}.
\]

Within each split, the attention kernel performs online softmax over only the KV tokens in that split. Therefore, Portix first applies the same suffix-product reconstruction inside each split:
\[
\tilde{A}_{s,i}
=
W_{s,i}
\prod_{j=i+1}^{T_s-1}(1-W_{s,j}),
\]
where $\tilde{A}_{s,i}$ is normalized only within split $s$:
\[
\tilde{A}_{s,i}
=
\frac{M_{s,i}}
{\sum_{k=0}^{T_s-1} M_{s,k}}.
\]

To make block weights comparable across splits, we need to reweight each split by its contribution to the global softmax normalization. Let
\[
Z_s = \sum_{k=0}^{T_s-1} M_{s,k}
\]
be the unnormalized attention-weight sum of split $s$. The global weight of split $s$ is:
\[
\alpha_s =
\frac{Z_s}{\sum_{s'} Z_{s'}}.
\]
FlashAttention exposes this information through the per-split log-sum-exp value:
\[
\mathrm{LSE}_s = \log Z_s.
\]
Thus,
\[
\alpha_s =
\frac{\exp(\mathrm{LSE}_s)}
{\sum_{s'} \exp(\mathrm{LSE}_{s'})}.
\]

Finally, the globally normalized attention-weight sum of block $i$ in split $s$ is:
\[
A_{s,i}
=
\alpha_s \tilde{A}_{s,i}.
\]
Substituting the within-split reconstruction gives:
\[
A_{s,i}
=
\alpha_s
W_{s,i}
\prod_{j=i+1}^{T_s-1}(1-W_{s,j}).
\]
Equivalently, using the within-split suffix factor $R_{s,i+1}$,
\[
R_{s,i+1}
=
\prod_{j=i+1}^{T_s-1}(1-W_{s,j}),
\]
we obtain:
\[
A_{s,i}
=
\alpha_s W_{s,i} R_{s,i+1}.
\]

This derivation shows that Portix can recover globally comparable block-level attention-weight sums under both regular and split-KV execution. The split-KV case only requires an additional reweighting step using the per-split log-sum-exp values already produced by the attention kernel.

\flushcolsend
\clearpage
\raggedend
\section{Migration Breakdown and Progressive Refill Dynamics}
\label{app:refill-dynamics}

\tabref{tab:supp-breakdown} compares single-request Qwen2.5-32B/GovReport migration under matched configurations, measured from migration initiation (effective bandwidth divides transferred KV bytes by time spent in transfer calls, including waits). Llumnix spent 30.3~ms on pre-allocation, 9,950.2~ms in transfer calls, and 71.0~ms on other operations; both systems took roughly 10~s in total and achieved similar effective bandwidth (0.231 vs.\ 0.235~GB/s), while early handoff allowed \sys to release the first source blocks at 2.461~s and emit its first destination token at 2.502~s (vs.\ 10.052~s and 10.101~s for Llumnix). \tabref{tab:supp-trace} traces historical KV availability at the destination for a 32K-context Mistral-7B request (TP=2, NCCL) from handoff completion, and \tabref{tab:supp-refill} reports average batch-by-batch refill progress across the eight-A800 MATH-500 serving runs (each batch column averages over requests requiring that batch, whereas the full-refill column averages over all requests completing refill).

\begin{table}[H]
\centering
\vspace*{4pt}
\caption{Matched Qwen2.5-32B/GovReport migration. Token and release times are measured from migration initiation.}
\label{tab:supp-breakdown}
\normalsize
\renewcommand{\arraystretch}{1.43}
\setlength{\tabcolsep}{2.5pt}
\begin{tabular*}{\linewidth}{@{\extracolsep{\fill}}lrr@{}}
\toprule
Metric & Llumnix & Portix \\
\midrule
\shortstack[l]{Application-level effective\\bandwidth (GB/s)} & 0.231 & 0.235 \\
Total migration latency (ms) & 10,051.5 & 9,882.8 \\
First destination-side token (s) & 10.101 & 2.502 \\
First source-KV release (s) & 10.052 & 2.461 \\
\bottomrule
\end{tabular*}
\end{table}

\begin{table}[H]
\centering
\vspace*{4pt}
\caption{Historical KV available at the destination for one 32K-context request. Tokens generated after handoff are excluded from the cache fractions.}
\label{tab:supp-trace}
\normalsize
\renewcommand{\arraystretch}{1.43}
\setlength{\tabcolsep}{2.5pt}
\begin{tabular*}{\linewidth}{@{\extracolsep{\fill}}lrrr@{}}
\toprule
Stage & \shortstack{Time after\\handoff (s)} & \shortstack{Decoding\\steps} & \shortstack{Historical KV\\available} \\
\midrule
Handoff complete & 0 & 0 & 20.46\% \\
First refill applied & 0.667 & 21 & 40.54\% \\
Second refill applied & 1.167 & 43 & 60.63\% \\
Third refill applied & 1.552 & 65 & 80.72\% \\
Full refill applied & 1.970 & 88 & 100\% \\
\bottomrule
\end{tabular*}
\end{table}

\newpage
\begin{table}[H]
\centering
\caption{Refill progress on eight A800 GPUs. Each event cell gives mean cumulative steps since handoff / mean fraction of historical KV newly added in that batch.}
\label{tab:supp-refill}
\normalsize
\renewcommand{\arraystretch}{1.43}
\setlength{\tabcolsep}{2.5pt}
\begin{tabular*}{\linewidth}{@{\extracolsep{\fill}}lrrrr@{}}
\toprule
QPS & First refill & Second refill & Third refill & \shortstack{Steps to\\full refill} \\
\midrule
4 & 13.5 / 25.2\% & 27.0 / 16.4\% & 45.7 / 19.3\% & 27.9 \\
5 & 14.8 / 23.0\% & 31.2 / 17.8\% & 50.0 / 17.5\% & 44.0 \\
6 & 12.8 / 19.5\% & 31.5 / 18.6\% & 50.8 / 16.3\% & 31.3 \\
7 & 13.3 / 24.8\% & 29.7 / 17.4\% & 48.6 / 19.1\% & 24.4 \\
\bottomrule
\end{tabular*}
\end{table}

\section{KV Cache Footprint Across GPUs and Backends}
\label{app:migration-memory}

\begin{figure*}[!t]
    \centering
    \begin{minipage}[t]{0.48\textwidth}
        \centering
        \includegraphics[width=\linewidth,trim={0bp 0bp 0bp 18bp},clip]{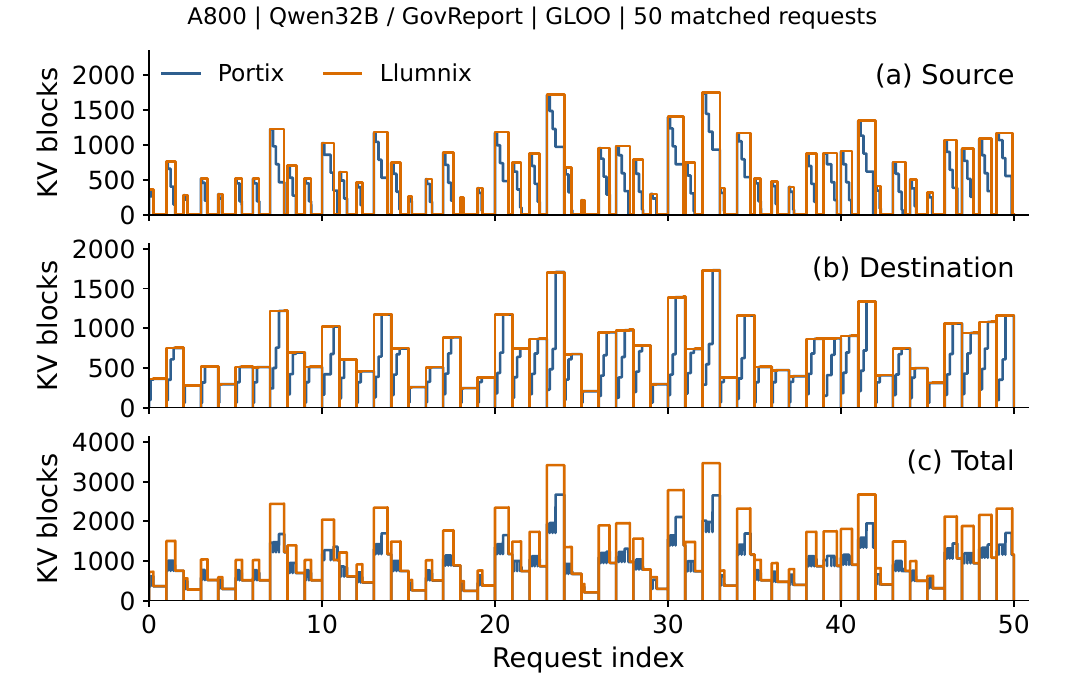}
        \caption{KV cache blocks per GovReport request for Qwen2.5-32B on two A800 GPUs using Gloo. Panels (a)--(c) show source, destination, and total occupancy.}
        \label{fig:migration_memory_a800_gloo}
        \Description{Three plots compare occupied KV cache blocks for Portix and Llumnix by request at the source, at the destination, and across both GPUs using Gloo.}
    \end{minipage}\hfill
    \begin{minipage}[t]{0.48\textwidth}
        \centering
        \includegraphics[width=\linewidth,trim={0bp 0bp 0bp 18bp},clip]{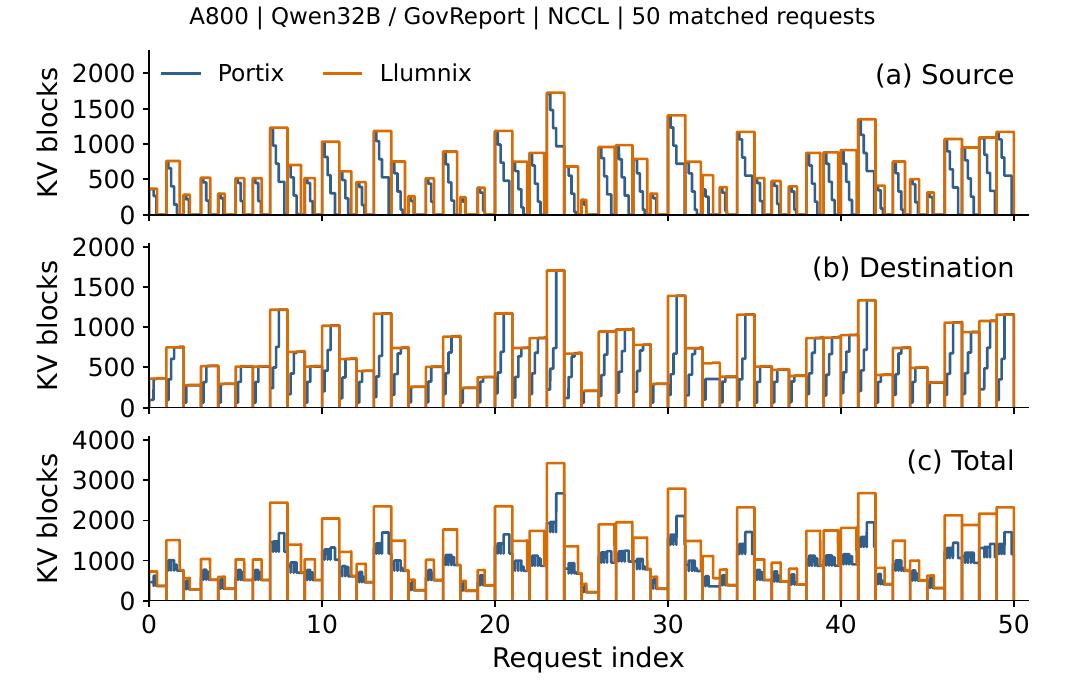}
        \caption{KV cache blocks per GovReport request for Qwen2.5-32B on two A800 GPUs using NCCL. Panels (a)--(c) show source, destination, and total occupancy.}
        \label{fig:migration_memory_a800_nccl}
        \Description{Three plots compare occupied KV cache blocks for Portix and Llumnix by request at the source, at the destination, and across both GPUs using NCCL.}
    \end{minipage}
\end{figure*}

To compare migration-time memory occupancy across GPU platforms and transfer backends, we measured occupied KV cache blocks for Qwen2.5-32B on GovReport over a fixed 10~s observation window per request, pairing each request across \sys and Llumnix and retaining pairs where both migrations succeeded (\tabref{tab:migration_memory}). Each A800 backend contributed 194 matched pairs; \figref{fig:migration_memory_a800_gloo} and \figref{fig:migration_memory_a800_nccl} visualize 50 matched pairs under Gloo and NCCL, respectively. Under NCCL, GPU communication contends with higher-priority source decoding streams, prolonging Llumnix's pre-release occupancy and widening \sys's source-side reduction to 42.66\% (32.56\% total).

\begin{table}[H]
    \centering
    \vspace*{5pt}
    \caption{Mean occupied KV cache blocks for Qwen2.5-32B on GovReport over a 10~s window per request. Reductions are relative to Llumnix.}
    \label{tab:migration_memory}
    \begingroup
    \small\renewcommand{\arraystretch}{1.45}
    \setlength{\tabcolsep}{2.25pt}
    \begin{tabular*}{\linewidth}{@{\extracolsep{\fill}}llrrr@{}}
        \toprule
        GPU / Backend & Location & \sys & Llumnix & Reduction \\
        \midrule
        RTX 3090 / Gloo & Source & 401.51 & 530.98 & 24.38\% \\
                        & Destination & 445.05 & 661.28 & 32.70\% \\
                        & Total & 846.55 & 1192.26 & 29.00\% \\
        \midrule
        A800 / Gloo & Source & 245.38 & 364.90 & 32.75\% \\
                    & Destination & 504.90 & 643.07 & 21.49\% \\
                    & Total & 750.28 & 1007.98 & 25.57\% \\
        \midrule
        A800 / NCCL & Source & 279.57 & 487.60 & 42.66\% \\
                    & Destination & 482.47 & 642.37 & 24.89\% \\
                    & Total & 762.04 & 1129.97 & 32.56\% \\
        \bottomrule
    \end{tabular*}
    \endgroup
\end{table}

\newpage
\section{Tail-Latency Stability Across Repeated Runs}
\label{app:repeated-tail-latency}

\tabref{tab:supp-tail-three} reports the three-run mean and sample standard deviation of per-run P99 TTFT on the 24$\times$RTX~3090 mixed workload.

\begin{table}[H]
\centering
\vspace*{3pt}
\caption{Mixed workload on 24 RTX~3090 GPUs. Each entry reports the mean $\pm$ sample SD of P99 TTFT in seconds across three runs of 500 requests per system and load.}
\label{tab:supp-tail-three}
\normalsize
\renewcommand{\arraystretch}{1.49}
\setlength{\tabcolsep}{3pt}
\begin{tabular*}{\linewidth}{@{\extracolsep{\fill}}lrrr@{}}
\toprule
QPS & vLLM & Llumnix & Portix \\
\midrule
5 & 26.263 $\pm$ 15.725 & 18.567 $\pm$ 6.072 & 8.211 $\pm$ 1.484 \\
5.5 & 33.599 $\pm$ 2.124 & 27.576 $\pm$ 24.349 & 13.060 $\pm$ 4.963 \\
6 & 31.092 $\pm$ 5.035 & 33.048 $\pm$ 18.919 & 21.613 $\pm$ 7.044 \\
6.5 & 30.025 $\pm$ 12.089 & 36.773 $\pm$ 26.007 & 19.787 $\pm$ 9.287 \\
\bottomrule
\end{tabular*}
\end{table}

\noindent\tabref{tab:supp-tail-ten} reports ten additional 500-request runs per system and load on 8$\times$A800 MATH-500, including sample standard deviations and nominal 95\% confidence intervals for the mean of per-run P99 TTFT.

\section{Per-Run Serving Quality on GovReport}
\label{app:govreport-serving-quality}

\tabref{tab:supp-gov} reports per-run workload and migrated-subset ROUGE-L across three 500-request Qwen2.5-32B serving runs on GovReport, pairing each migrated request with its corresponding vLLM output. Among the 5--6 migrated requests per run, mean ROUGE-L rose in Run~1 and decreased slightly in Runs~2--3; subset means alone do not determine the frequency of large individual drops.

\newpage
\begin{table}[H]
\centering
\caption{MATH-500 on eight A800 GPUs, ten additional runs per system and load. The nominal 95\% confidence interval is for the mean of the per-run P99 TTFT values (in seconds).}
\label{tab:supp-tail-ten}
\small
\renewcommand{\arraystretch}{1.14}
\setlength{\tabcolsep}{3pt}
\begin{tabular*}{\linewidth}{@{\extracolsep{\fill}}llrrl@{}}
\toprule
QPS & System & \shortstack{Mean P99\\TTFT} & \shortstack{Sample\\SD} & \shortstack{Nominal\\95\% CI} \\
\midrule
4 & vLLM & 5.388 & 3.273 & [3.047, 7.729] \\
4 & Llumnix & 6.230 & 4.071 & [3.318, 9.142] \\
4 & Portix & 1.714 & 0.742 & [1.143, 2.284] \\
\midrule
5 & vLLM & 4.787 & 1.569 & [3.580, 5.993] \\
5 & Llumnix & 4.799 & 1.697 & [3.380, 6.217] \\
5 & Portix & 1.959 & 0.835 & [1.317, 2.601] \\
\midrule
6 & vLLM & 5.776 & 2.090 & [4.281, 7.271] \\
6 & Llumnix & 5.209 & 1.301 & [4.279, 6.140] \\
6 & Portix & 1.845 & 0.893 & [1.206, 2.484] \\
\midrule
7 & vLLM & 5.707 & 1.556 & [4.593, 6.820] \\
7 & Llumnix & 4.750 & 2.234 & [3.152, 6.348] \\
7 & Portix & 1.130 & 0.336 & [0.889, 1.371] \\
\bottomrule
\end{tabular*}
\end{table}

\begin{table}[H]
\centering
\caption{Qwen2.5-32B on GovReport. Overall change is relative to the vLLM workload mean of 0.357449. The last two columns give mean ROUGE-L on the migrated requests and their vLLM counterparts.}
\label{tab:supp-gov}
\small
\renewcommand{\arraystretch}{1.1}
\setlength{\tabcolsep}{2.25pt}
\begin{tabular*}{\linewidth}{@{\extracolsep{\fill}}lrrrrr@{}}
\toprule
Run & Migrated & \shortstack{Overall\\Portix} & \shortstack{Relative\\change} & \shortstack{Migrated\\vLLM} & \shortstack{Migrated\\Portix} \\
\midrule
1 & 6 & 0.357580 & +0.0366\% & 0.340020 & 0.350967 \\
2 & 5 & 0.357325 & \ensuremath{-}0.0347\% & 0.395144 & 0.382780 \\
3 & 5 & 0.357366 & \ensuremath{-}0.0232\% & 0.383015 & 0.374698 \\
\bottomrule
\end{tabular*}
\end{table}

\end{document}